\documentclass{aa}  

\usepackage{graphicx}
\usepackage{txfonts}
\usepackage{lipsum}
\usepackage{subcaption}         % necessary for continued figures, example in section 3
\usepackage{lscape}             % to rotate a single page table, example in appendix.
\usepackage{placeins}           % useful with \FloatBarrier, to keep 
\begin{document}

%%%%%%%%%%%%%%%%%%%%%%%%%%%%%%%%%%%%%%%%
% if you use custom commands in your title,
% ensure to check your title when submitting!
%%%%%%%%%%%%%%%%%%%%%%%%%%%%%%%%%%%%%%%%
   \title{Modelling the formation and evolution of AM CVn binaries with various magnetic braking prescriptions}

   %\subtitle{Subtitle}

%%%%%%%%%%%%%%%%%%%%%%%%%%%%%%%%%%%%%%%%
% Please separate each author with the \and command
%
% Use the \corrauth to provide the corresponding
% author address. It will be automatically inserted as 
% footnote in the PDF output.
%
% Please DO NOT include ORCIDs next to author names.
% Instead, please provide an active address for each coauthor:
% it will be automatically extracted by EDPS editorial system, 
% and co-authors will be be able to authenticate their ORCID.
%
% Only authenticated ORCIDs will be taken into account.
% ORCIDs included here will be removed.
%%%%%%%%%%%%%%%%%%%%%%%%%%%%%%%%%%%%%%%%

   \author{Jian Mou\inst{1,2,3}\corrauth{moujian@ynao.ac.cn}        % use \corrauth for the corresponding author
        \and Hai-Liang Chen\inst{1,3}\corrauth{chenhl@ynao.ac.cn}
        \and Hongwei Ge\inst{1,3}\email{}
        \and Dengkai Jiang\inst{1,3}\email{}
        \and Zhenwei Li\inst{1,3}\email{}
        \and Xuefei Chen\inst{1,3}\email{}
        \and Zhanwen Han\inst{1,3}\email{}
        }
%\fnmsep\thanks{}
   \institute{Yunnan Observatories, Chinese Academy of Sciences (CAS), Kunming 650216, People's Republic of China
   \and School of Astronomy and Space Science, University of Chinese Academy of Sciences (UCAS), Beijing 100049, People's Republic of China
   \and International Centre of Supernovae (ICESUN), Yunnan Key Laboratory of Supernova Research, Kunming 650216, People's Republic of China}

   \date{Received September 30, 20XX}

% \abstract{}{}{}{}{}
% 5 {} token are mandatory
 
  \abstract
   {AM Canum Venaticorum (AM CVn) systems are a class of ultracompact binaries with hydrogen-deficient donors. They are important for studies of binary evolution, low-frequency gravitational waves, and accretion physics. However, their formation and evolution, particularly the influence of magnetic braking (MB), are still not well understood.}
   {We investigate the influence of MB on the formation and evolution of AM CVns through the CV channel, and compare the results with different observations.} 
   {Using the stellar evolution code \texttt{MESA}, we calculate binary evolutionary sequences with initial donor masses of $1.0-1.5\,{\rm M}_\odot$, CO white dwarf masses of $0.5-1.3\,{\rm M}_\odot$, and orbital periods of $0.5-8.0\,{\rm d}$. We consider five MB prescriptions in our calculation and study the properties of AM CVns.}
   {In the CV channel, AM CVn binaries arise either from WD binaries in which the donors initiate mass transfer near the end of the main sequence without an intervening detached phase, or from a detached CO WD–He WD pair that subsequently transfers helium from the He WD onto the CO WD. The initial parameter space that produces AM CVn binaries depends on the MB prescription adopted. Moreover, beyond the orbital-period minimum, the MB prescription of \cite{Van2019} is considerably stronger than the alternatives. AM CVn binary models computed with this prescription reproduce the observed AM CVn population in all four diagnostic planes—orbital period versus donor mass, donor mass versus donor radius, orbital period versus donor effective temperature, and orbital period versus X-ray luminosity—whereas models based on the other MB prescriptions cannot.}
   {MB plays a key role in the formation and evolution of AM CVn binaries, and reproducing the observed population requires a comparatively strong MB prescription. Within our adopted assumptions, the CARB prescription of \cite{Van2019} yields the best overall agreement with the observations. These evolutionary grids also provide a basis for future binary population synthesis calculations.}

   %\keywords{binaries: close -
   %methods: numerical -
   %stars: evolution - white dwarfs}
   \maketitle
   \nolinenumbers

%AM Canum Venaticorum (AM CVn),magnetic braking (MB),Convection and Rotation Boosted (CARB)

%Its broader parameter space does not necessarily imply a larger contribution to the Galactic AM CVn population.
%%%%%%%%%%%%%%%%%%%%%%%%%%%%%%%%%%%%%%%%%%%%%%%%%%%%%%%%%%%%%%
\section{Introduction}
AM CVn systems are ultracompact, semidetached binaries in which a white dwarf (WD) accretes hydrogen-deficient material from a compact donor through Roche-lobe overflow (RLOF) \citep[e.g.][]{Nelemans2001,Solheim2010}. Depending on the formation channel, the donor may be degenerate or semi-degenerate \citep[e.g.][]{Nelemans2001,green2018}. These systems typically have orbital periods of a few minutes to about an hour \citep{Ramsay2018}.
%AM Canum Venaticorum (AM CVn),white dwarf (WD),Roche-lobe overflow (RLOF)
AM CVn systems provide important laboratories for studying mass transfer stability, tidal coupling, and angular momentum evolution in ultracompact binaries with extreme mass ratios \citep{Marsh2004,Fuller2012,Kremer2015,Chen-H-L2022}. Their helium-dominated accretion discs provide opportunities to study thermal-viscous instabilities, outbursts, and disc winds \citep{Kotko2012,Kusterer2014}. Helium accumulation on the accreting WD can trigger unstable helium-shell burning and recurrent helium flashes, whose properties depend on the accretion rate and WD mass \citep{Taam1980,Fujimoto1982,ShenBildsten2009,Piersanti2014,Wu2017}. Under certain conditions, the final helium flash may become dynamical and produce a faint, rapidly evolving thermonuclear transient known as a ".Ia" supernova \citep{Bildsten2007,Shen2010}. However, it is still unclear whether such an explosion is not an inevitable outcome of AM CVn evolution \citep[e.g.][]{Piersanti2015,Piersanti2019}. AM CVn systems are also promising sources of gravitational waves (GWs) for space-based observatories such as Laser Interferometer Space Antenna (LISA), TianQin, and Taiji \citep{Luo2016,Ruan2020,Amaro-Seoane2023}. Some known systems have well-constrained electromagnetic properties and sufficiently strong predicted GW signals to serve as verification binaries for space-based GW detectors \citep{Kupfer2018}.
%AM Canum Venaticorum (AM CVn),white dwarf (WD),Roche-lobe overflow (RLOF),gravitational waves (GWs),Laser Interferometer Space Antenna (LISA),gravitational wave (GW)

%As the properties of AM CVn systems became better understood, research increasingly focused on their formation and evolution. Three main formation channels have been proposed.
%AM Canum Venaticorum (AM CVn),white dwarf (WD),Roche-lobe overflow (RLOF),gravitational waves (GWs),Laser Interferometer Space Antenna (LISA),gravitational wave (GW),common-envelope (CE),carbon-oxygen white dwarf (CO WD),helium white dwarf (He WD),gravitational wave radiation (GWR)

Regarding the formation of AM CVn binaries, three channels have been proposed. 
The first is the double-white-dwarf (DWD) channel, which has been extensively studied. In this scenario, the progenitor binary typically undergoes two common-envelope (CE) phases, forming a compact binary consisting of a carbon-oxygen white dwarf (CO WD) and a low-mass helium white dwarf (He WD) \citep{Nelemans2001}. Gravitational wave radiation (GWR) then removes orbital angular momentum, causing the binary to shrink until the He WD fills its Roche lobe and begins transferring helium-rich material to the CO WD \citep{Paczynski1967,Faulkner1972}. The survival of the system depends on the stability of mass transfer, which is affected by the mass ratio, donor structure, accretion geometry, and angular momentum exchange between the accretor and the orbit \citep{Marsh2004,Deloye2007}. Unstable mass transfer leads to a merger rather than a long-lived AM CVn system. In addition, if the mass transfer rate exceeds the maximum rate for stable helium burning, the accreting WD may expand and trigger a CE phase. Based on this assumption, \citet{Chen-H-L2022} proposed an additional survival criterion by requiring the maximum mass transfer rate to remain below the upper limit for stable helium burning.
%AM Canum Venaticorum (AM CVn),white dwarf (WD),Roche-lobe overflow (RLOF),gravitational waves (GWs),Laser Interferometer Space Antenna (LISA),gravitational wave (GW),common-envelope (CE),carbon-oxygen white dwarf (CO WD),helium white dwarf (He WD),gravitational wave radiation (GWR)

The second is the helium-star channel, in which a helium core-burning star transfers material to a WD\citep{Savonije1986,Iben1987,Yungelson2008}. The donor has lost most of its hydrogen-rich envelope through earlier binary interactions and may begin RLOF while still non-degenerate or partially degenerate. Its mass-radius relation therefore differs from that of a cold He WD. As mass transfer proceeds, the donor gradually becomes more degenerate. The chemical composition of the transferred material depends on the donor's evolutionary state at the onset of RLOF. Donors that have undergone more helium burning may show enhanced carbon and oxygen abundances and reduced nitrogen abundances compared with He WD donors. Abundance ratios such as $\mathrm{N/C}$, $\mathrm{N/O}$, $\mathrm{O/He}$, and $\mathrm{O/C}$ can therefore help distinguish the formation channel of AM CVn binaries, although their predicted abundance ranges may overlap \citep{Nelemans2010}.
%AM Canum Venaticorum (AM CVn),white dwarf (WD),Roche-lobe overflow (RLOF),gravitational waves (GWs),Laser Interferometer Space Antenna (LISA),gravitational wave (GW),common-envelope (CE),carbon-oxygen white dwarf (CO WD),helium white dwarf (He WD),gravitational wave radiation (GWR),cataclysmic-variable (CV),main-sequence (MS),Hertzsprung gap (HG),Angular momentum loss (AML)

The third is the cataclysmic-variable (CV) channel\citep[e.g.][]{Podsiadlowski2003}. 
%, which generally involves only one CE phase. After this phase,
In this channel, a WD is paired with a main-sequence (MS) donor. 
The RLOF begins when the donor is near the end of core hydrogen burning or during the Hertzsprung gap (HG). At this point, the donor may already have a helium-enriched core. Angular momentum loss (AML), driven initially mainly by magnetic braking (MB) and later increasingly by GWR, causes the binary to shrink and drives continued mass transfer. As the donor loses its hydrogen-rich envelope, the system may reach an ultrashort orbital period, while the donor becomes increasingly helium-rich and degenerate. The evolutionary outcome depends strongly on the donor's evolutionary state at the onset of mass transfer and the adopted AML prescription \citep{Podsiadlowski2003,Kalomeni2016,Liu-W-M2021,Sarkar2023-2}.
%AM Canum Venaticorum (AM CVn),white dwarf (WD),Roche-lobe overflow (RLOF),gravitational waves (GWs),Laser Interferometer Space Antenna (LISA),gravitational wave (GW),common-envelope (CE),carbon-oxygen white dwarf (CO WD),helium white dwarf (He WD),gravitational wave radiation (GWR),cataclysmic-variable (CV),main-sequence (MS),Hertzsprung gap (HG),Angular momentum loss (AML),magnetic braking (MB)

%The CV channel was traditionally considered a minor contributor to the AM CVn population because of its narrow range of initial binary parameters and the expectation that the donor would retain detectable hydrogen \citep{Nelemans2004,Nelemans2010}. However, these predictions depend strongly on the adopted MB prescription. 

In recent years, a few new MB prescriptions are proposed \citep[e.g.][]{Van2019,VI2019,Sarkar2023-1} and modelling the evolution of low-mass x-ray binaries with these new MBs suggest that a stronger magnetic braking is needed \citep[e.g.][]{cthc21,dlgs21}. Following this idea, \citet{Belloni2023} demonstrated that the stronger Convection and Rotation Boosted (CARB) MB can expand the initial parameter space for AM CVn formation and produce systems with undetectably low surface hydrogen abundances. \citet{Sarkar2023-2} found that their double-dynamo MB model leads to shorter AML timescales and a larger formation parameter space than conventional MB prescriptions, while also producing different evolutionary tracks. Furthermore, \citet{Tang2026} have modelled the evolution of CVs with different kinds of MB prescriptions. They found the saturated, boosted, and disrupted MB model can better reproduce some observations but failed in explain some other problems, such as the period bouncer. 

%AM Canum Venaticorum (AM CVn),white dwarf (WD),Roche-lobe overflow (RLOF),gravitational waves (GWs),Laser Interferometer Space Antenna (LISA),gravitational wave (GW),common-envelope (CE),carbon-oxygen white dwarf (CO WD),helium white dwarf (He WD),gravitational wave radiation (GWR),cataclysmic-variable (CV),main-sequence (MS),Hertzsprung gap (HG),Angular momentum loss (AML),magnetic braking (MB)

The aim of this work is to comprehensively investigate the effects of different MB prescriptions on the formation and evolution of AM CVn systems through the CV channel. In this work, we consider five different MB prescriptions, examining their effects on their formation and evolution. Then we compare our models with the observations.

The remainder of this paper is organized as follows. In Sect.~\ref{sec:Method and assumptions}, we describe the physical assumptions, MB prescriptions, and numerical methods used in our simulations. In Sect.~\ref{sec:Results}, we present our evolutionary results, including the effects of different MB prescriptions on binary evolution and the initial parameter spaces for AM CVn formation. In Sect.~\ref{sec:Discussions}, we compare our theoretical predictions with observations in the $P_{\rm orb}-M_{\rm d}$, $M_{\rm d}-R_{\rm d}$, $P_{\rm orb}-T_{\rm eff}$, $P_{\rm orb}-\dot{P}_{\rm orb}$, and $P_{\rm orb}-L_{\rm X}$ planes, and discuss their implications for binary population synthesis (BPS). Finally, in Sect.~\ref{sec:Conclusions}, we summarize our main conclusions.
% white dwarf (WD)，Roche-lobe overflow (RLOF)，gravitational waves (GWs)，gravitational wave (GW)，AM Canum Venaticorum (AM CVn)，gravitational wave radiation (GWR)，cataclysmic variables (CVs)，double-white-dwarf (DWD)，Sloan Digital Sky Survey (SDSS)，common-envelope (CE)，carbon-oxygen white dwarf (CO WD)，helium white dwarf (He WD)，cataclysmic-variable (CV)，main-sequence (MS)，Hertzsprung gap (HG)，Angular momentum loss (AML)，magnetic braking (MB)

%%%%%%%%%%%%%%%%%%%%%%%%%%%%%%%%%%%%%%%%%%%%%%%%%%%%%%%%%%%%%%
\section{Method and Assumptions}
\label{sec:Method and assumptions}
In this work, we use the one-dimensional stellar evolution code \texttt{MESA} (version r24.08.1; \citealt{Paxton2011,Paxton2013,Paxton2015,Paxton2018,Paxton2019,Paxton2023}) to model binaries consisting of a CO WD and a MS donor. We assume circular orbits throughout the binary evolution. Our numerical methods and assumptions are similar to those adopted by \citet{Mou2026} and compute a grid of their evolution. Below, we summarize the main assumptions of our calculations.

The initial binary grid was constructed over the following parameter ranges:
\begin{equation}
\mathrm{initial\ grid} = 
\begin{cases}
    M_{\mathrm{d}}^{\rm i} = 1.0\,\mbox{-}\,1.5\,{\rm M}_{\odot},\quad \Delta M_{\mathrm{d}}^{\rm i} = 0.1\,{\rm M}_{\odot}, \\
    M_{\mathrm{CO}}^{\rm i} = 0.5\,\mbox{-}\,1.3\,{\rm M}_{\odot},\quad \Delta M_{\mathrm{CO}}^{\rm i} = 0.1\,{\rm M}_{\odot}, \\
    P_{\mathrm{orb}}^{\rm i} = 0.5\,\mbox{-}\,8.0\,{\rm d},\quad \Delta P_{\mathrm{orb}}^{\rm i} = 0.1\,{\rm d},
\end{cases}
\end{equation}
where $M_{\mathrm{d}}^{\rm i}$, $M_{\mathrm{CO}}^{\rm i}$, and $P_{\mathrm{orb}}^{\rm i}$ denote the initial masses of the MS donor and CO WD, and the initial orbital period, respectively. The grid spacings are 0.1 solar masses for both initial masses and 0.1 days for the initial orbital period.

For low-temperature radiative opacities, we adopt the tables of \citet{Freedman2008, Freedman2014}, which include molecular opacity contributions but neglect those from condensates (grains). These tables extend down to temperatures of approximately $75\,\mathrm{K}$. We adopt a metallicity of $Z=0.02$ and a mixing-length parameter of $\alpha_{\mathrm{MLT}}=2.0$, and neglect convective overshooting. Throughout the binary evolution, the CO WD is treated as a point mass, without explicitly modeling its internal structure.

We calculate the donor's stellar wind mass-loss rate using the prescription of \citet{Reimers1975}:
\begin{equation}
\dot{M}_{\mathrm{d},\mathrm{wind}} = -4 \times 10^{-13} \, {\rm M}_{\odot} \, \mathrm{yr}^{-1} \, \eta_{\mathrm{R}} \left( \frac{R_\mathrm{d}}{{\rm R}_{\odot}} \right) \left( \frac{L_\mathrm{d}}{{\rm L}_{\odot}} \right) \left( \frac{{\rm M}_{\odot}}{M_\mathrm{d}} \right),
\end{equation}
where $R_{\mathrm d}$, $L_{\mathrm d}$, and $M_{\mathrm d}$ are the radius, luminosity, and mass of the donor, respectively; ${\rm R}_\odot$, ${\rm L}_\odot$, and ${\rm M}_\odot$ are the corresponding solar values; and we adopt $\eta_{\mathrm R}=0.5$.

We consider three different mechanisms of orbital AML: gravitational wave radiation (GWR), mass loss (ML), and magnetic braking (MB).

\subsection{Gravitational Wave Radiation}
When the orbital period of a binary system is very short, GWR becomes important in driving orbital AML. For a circular binary, the AML rate due to GWR is given by \citet{Landau1975}:
\begin{equation}
\dot{J}_{\rm GWR}
=-\frac{32}{5c^5}
\left(\frac{2\pi G}{P_{\rm orb}}\right)^{7/3}
\frac{(M_{\rm d}M_{\rm CO})^2}
{(M_{\rm d}+M_{\rm CO})^{2/3}},
\end{equation}
where $G$ is the gravitational constant, $c$ is the speed of light, $P_{\rm orb}$ is the orbital period, and $M_{\rm d}$ and $M_{\rm CO}$ are the masses of the donor and CO WD, respectively.

\subsection{Mass Loss}
The orbital AML due to ML, including stellar winds and non-conservative mass transfer, is calculated using the prescription implemented in \texttt{MESA} \citep{Paxton2015}:
\begin{equation}
\label{eq:J_ml}
\begin{aligned}
\dot J_{\rm ML}={}&
\left[
\dot M_{\rm d,wind}M_{\rm a}^{2}
+(1-\eta)\dot M_{\rm RLOF}M_{\rm d}^{2}
\right]\times\frac{a^{2}\Omega}{(M_{\rm d}+M_{\rm a})^{2}},
\end{aligned}
\end{equation}
where $\dot M_{\rm d,wind}$ and $\dot M_{\rm RLOF}$ are the donor wind mass-loss rate and the mass-transfer rate through RLOF, respectively. Both rates are defined as negative. The quantities $M_{\rm d}$ and $M_{\rm a}$ are the donor and accretor masses, respectively, $a$ is the orbital separation, and $\Omega=2\pi/P_{\rm orb}$ is the orbital angular velocity. The first term represents the orbital angular momentum carried away by the donor wind, while the second term accounts for the transferred material that is not retained by the accretor and is assumed to leave the system with the specific orbital angular momentum of the accretor.

In our calculation, we calculate the mass-transfer rate through RLOF using the prescription of \citet{Ritter1988}. The mass transfer process is non-conservative and only a fraction (i.e. $\eta$) of the transferred material can be retained by the CO WDs. The total mass-retention efficiency $\eta$ is calculated from the hydrogen- and helium-burning retention efficiencies, as described below.

The mass-retention efficiency of the CO WD depends primarily on its mass and accretion rate \citep[e.g.,][]{hachisu1999,chl2019}. We adopt the prescription of \citet{hachisu1999} for hydrogen-burning process. The helium-layer growth rate is then given by $\dot{M}_{\mathrm{He}}=\eta_{\mathrm H}|\dot{M}_{\mathrm{RLOF}}|$, where $\eta_{\mathrm H}$ is the hydrogen mass-retention efficiency, with
\begin{equation}
\eta_{\mathrm{H}} =
\left\{
\begin{array}{ll}
\dot{M}_{\mathrm{cr}} / |\dot{M}_{\mathrm{RLOF}}|, & \text{if } |\dot{M}_{\mathrm{RLOF}}| > \dot{M}_{\mathrm{cr}}, \\
1, & \text{if } \dot{M}_{\mathrm{cr}} \geq |\dot{M}_{\mathrm{RLOF}}| \geq \frac{1}{8} \dot{M}_{\mathrm{cr}}, \\
0, & \text{if } |\dot{M}_{\mathrm{RLOF}}| < \frac{1}{8} \dot{M}_{\mathrm{cr}},
\end{array}
\right.
\end{equation}
where, $\dot{M}_{\mathrm{cr}}$ denotes the critical accretion rate, which is calculated as follows:
\begin{equation}
\label{eq:critical_h_acc}
\dot{M}_{\mathrm{cr}}
=5.3\times10^{-7}\,
{\rm M}_{\odot}\,\mathrm{yr}^{-1}
\frac{1.7-X_{\rm H,surf}}{X_{\rm H,surf}}
\left(\frac{M_{\mathrm{CO}}}{{\rm M}_{\odot}}-0.4\right),
\end{equation}
where $X_{\rm H,surf}$ is the surface hydrogen mass fraction of the donor.

Regarding the helium-burning process, we adopt the mass-retention efficiencies of \citet{Kato2004}. Defining $x=\log_{10}[\dot{M}_{\mathrm{He}}/({\rm M}_{\odot}\,\mathrm{yr}^{-1})]$, the adopted fitting formulae are:
\begin{subequations}
\begin{align}
% M_CO = 1.35 Msun
&1.35\,{\rm M}_\odot \leq M_{\rm CO} < 1.38\,{\rm M}_\odot: \notag\\
&\eta_{\rm He} =
\begin{cases}
-0.115(x+5.7)^2+1.01, & -7.4 < x < -6.05,\\
1, & x \geq -6.05,\\
0, & x \leq -7.4.
\end{cases}
\\[1.5ex]
%
% M_CO = 1.30 - 1.35 Msun
&1.30\,{\rm M}_\odot \leq M_{\rm CO} < 1.35\,{\rm M}_\odot: \notag\\
&\eta_{\rm He} =
\begin{cases}
-0.175(x+5.35)^2+1.03, & -7.35 < x < -5.83,\\
1, & x \geq -5.83,\\
0, & x \leq -7.35.
\end{cases}
\\[1.5ex]
%
% M_CO = 1.20 - 1.30 Msun
&1.20\,{\rm M}_\odot \leq M_{\rm CO} < 1.30\,{\rm M}_\odot: \notag\\
&\eta_{\rm He} =
\begin{cases}
0.54x+4.16, & -7.06 < x < -5.95,\\
-0.54(x+5.6)^2+1.01, & -5.95 \leq x < -5.76,\\
1, & x \geq -5.76,\\
0, & x \leq -7.06.
\end{cases}
\\[1.5ex]
%
% M_CO = 1.00 - 1.20 Msun
&1.00\,{\rm M}_\odot \leq M_{\rm CO} < 1.20\,{\rm M}_\odot: \notag\\
&\eta_{\rm He} =
\begin{cases}
-0.35(x+5.6)^2+1.01, & -6.92 < x < -5.93,\\
1, & x \geq -5.93,\\
0, & x \leq -6.92.
\end{cases}
\\[1.5ex]
%
% M_CO = 0.90 - 1.0 Msun
&0.90\,{\rm M}_\odot \leq M_{\rm CO} < 1.00\,{\rm M}_\odot: \notag\\
&\eta_{\rm He} =
\begin{cases}
-0.35(x+5.6)^2+1.07, & -6.88 < x < -6.05,\\
1, & x \geq -6.05,\\
0, & x \leq -6.88.
\end{cases}
\\[1.5ex]
%
% M_CO = 0.80 - 0.90 Msun
&0.80\,{\rm M}_\odot \leq M_{\rm CO} < 0.90\,{\rm M}_\odot: \notag\\
&\eta_{\rm He} =
\begin{cases}
-0.35(x+6.1)^2+1.02, & -6.5 < x < -6.34,\\
1, & x \geq -6.34,\\
0, & x \leq -6.5.
\end{cases}
\\[1.5ex]
%
% M_CO < 0.80 Msun
&M_{\rm CO} < 0.80\,{\rm M}_\odot: \notag\\
&\eta_{\rm He} = 1.
\end{align}
\end{subequations}

Therefore the net mass-growth rate of the CO WD and the total mass-retention efficiency are given by
\begin{equation}
\label{eq:wd_growth}
\dot{M}_{\mathrm{CO}}
=\eta_{\mathrm{He}}\eta_{\mathrm H}
|\dot{M}_{\mathrm{RLOF}}|,
\qquad
\eta=\eta_{\mathrm H}\eta_{\mathrm{He}}.
\end{equation}

\subsection{Magnetic Braking}
MB plays an important role in the orbital evolution of close binaries, but its strength and dependence on stellar properties remain uncertain. We assume that the donor is tidally synchronized with the orbit, such that its spin angular velocity equals the orbital angular velocity, \(\Omega=2\pi/P_{\mathrm{orb}}\). To investigate the effects of MB on the formation and evolution of AM CVn systems through the evolved CV channel, we adopt five commonly used MB prescriptions, as described below.

\subsubsection{The MB prescriptions of \citet{Rappaport1983} and \citet{Van2019}}
The classical MB prescription of \citet{Rappaport1983} is widely used in binary evolution studies and is implemented in \texttt{MESA}. Based on the empirical spin-down relation for solar-type stars established by \citet{Skumanich1972}, it is expressed as
\begin{equation}
\label{eq:Rap1983}
\dot{J}_\mathrm{mb,sk} = -3.8 \times 10^{-30} M_\mathrm{d} {\rm R}_\odot^4 \left( \frac{R_\mathrm{d}}{{\rm R}_\odot} \right)^{\gamma_{\mathrm{mb}}} \Omega^3 \, \mathrm{dyn\ cm},
\end{equation}
where, $M_{\rm d}$, $R_{\rm d}$, and $\Omega$ are the donor mass, radius, and angular velocity, respectively. We adopt $\gamma_{\rm mb}=4.0$ for the MB power-law index.

To explain the observed mass-transfer rates of persistent neutron-star low-mass X-ray binaries (NS LMXBs), \citet{Van2019} extended the classical prescription of \citet{Rappaport1983} by introducing additional scaling factors for stellar rotation, convective turnover time, and stellar wind mass-loss rate. The resulting prescription is given by
\begin{equation}
\label{eq:Van2019}
\dot{J}_{\mathrm{mb,boost}} = \dot{J}_{\mathrm{mb,sk}} \left( \frac{\Omega}{\Omega_\odot} \right)^{\beta} \left( \frac{\tau_{\mathrm{conv}}}{\tau_{\odot,\mathrm{conv}}} \right)^{\xi} \left( \frac{|\dot{M}_{\mathrm{d,wind}}|}{|\dot{\rm M}_{\odot,\mathrm{wind}}|} \right)^{\alpha},
\end{equation}
where $\dot{J}_{\rm mb,sk}$ is the standard MB torque given by Eq.~\eqref{eq:Rap1983}, with $\gamma_{\rm mb}=4.0$. The quantities $\Omega$, $\tau_{\rm conv}$, and $\dot{M}_{\rm d,wind}$ are the donor's spin angular velocity, convective turnover time, and wind mass loss rate, respectively. The corresponding solar values are $\Omega_\odot \approx 3\times10^{-6}\,\mathrm{s}^{-1}$, $\tau_{\odot,\rm conv}\approx2.8\times10^6\,\mathrm{s}$, and $|\dot{\rm M}_{\odot,\rm wind}|= 2.54\times10^{-14}\,{\rm M}_\odot\ \mathrm{yr}^{-1}$ \citep{Carroll2006}.

Following \citet{Van2019}, we consider four sets of
dimensionless exponents $(\beta,\xi,\alpha)$:
\begin{equation}
(\beta,\xi,\alpha)=
\begin{cases}
(0,0,0)  & \text{Van000: standard MB} \\
(0,2,0)  & \text{Van020: convection-boosted MB} \\ 
(0,2,1)  & \text{Van021: intermediate MB} \\
(2,4,1)  & \text{Van241: wind-boosted MB} 
\end{cases}.
\end{equation}

\subsubsection{The MB prescription of \citet{Reiners2012}}
Traditional MB prescriptions have difficulty explaining the rotational evolution of very low-mass stars. To address this issue, the radius-dependent MB prescription (hereafter RM2012) incorporates magnetic saturation and assumes a radial magnetic field geometry. The corresponding AML rate is given by:
\begin{equation}
\dot{J}_{\mathrm{mb,rm}} = 
\begin{cases}
-C\Omega \left( \frac{R_\mathrm{d}^{16}}{M_\mathrm{d}^2} \right)^{1/3}  \quad &   \quad \Omega \geq \Omega_\mathrm{crit}\\
-C \left( \frac{\Omega}{\Omega_\mathrm{crit}} \right)^4 \Omega \left( \frac{R_\mathrm{d}^{16}}{M_\mathrm{d}^2} \right)^{1/3}  \quad &  \quad \Omega < \Omega_\mathrm{crit}
\end{cases},
\end{equation}
with
\begin{equation}
\label{eq:RM2012}
C \equiv \frac{2}{3} \left( \frac{B_{\mathrm{crit}}^8}{{\rm G}^2 K_V^4 |\dot{M}_{\mathrm{d,wind}}|} \right)^{1/3},
\end{equation}
where, $G$ is the gravitational constant, while $B_{\rm crit}$ and $\Omega_{\rm crit}$ are the critical magnetic field strength and angular velocity, respectively. The parameter $K_{\rm V}$ is a dimensionless wind velocity scaling factor, and $\dot M_{\rm d,wind}$ is the donor wind mass loss rate. The quantities $M_{\rm d}$ and $R_{\rm d}$ are the donor mass and radius, respectively. Following RM2012, we adopt $C=2.66\times10^3\,(\mathrm{g}^5\,\mathrm{cm}^{-10}\,\mathrm{s}^{-3})^{1/3}$ and $\Omega_{\rm crit}=8.56\times10^{-6}\,\mathrm{s}^{-1}$.

\subsubsection{The MB prescription of \citet{Matt2012}}
Building on the work of \citet{Matt2008}, this MB prescription (hereafter Matt2012) was derived from two-dimensional axisymmetric magnetohydrodynamic (MHD) simulations of magnetized stellar winds with dipolar magnetic fields. The resulting AML rate is given by:
\begin{equation}
\label{eq:Matt2012}
\dot{J}_{\mathrm{mb, matt}} = - \frac{K_1^2}{({\rm 2G})^m} \overline{B}^{4m}_* {|\dot{M}_{\mathrm{d,wind}}|}^{1-2m} \frac{R_{\mathrm{d}}^{5m+2}}{M_{\mathrm{d}}^m} \frac{\Omega}{\left(K_2^2 + 0.5u^2\right)^m},
\end{equation}
where, $G$ is the gravitational constant, and $\Omega$ is the donor's spin angular velocity. Following \citet{Amard2016}, the dimensionless parameters $K_1=6.7$, $K_2=0.506$, and $m=0.17$ are adopted. The quantities $\overline{B}_*$, $M_{\rm d}$, $R_{\rm d}$, and $\dot M_{\rm d,wind}$ are the donor's mean surface magnetic field strength, mass, radius, and wind mass loss rate, respectively. The mean magnetic field strength is given by $\overline{B}_*=f_*B_*$, where $f_*$ is the magnetic filling factor, representing the fraction of the stellar surface covered by magnetic fields \citep{Saar1996}, and $B_*$ is the reference magnetic field strength, taken to be the solar value ($B_\odot=1 \mathrm{G}$, \citealt{Deng-Zhu-Ling2021}). Following \citet{Amard2016}, we calculate the magnetic filling factor as follows:
\begin{equation}
f_* = \frac{0.4}{\left[1 + \left({x}/{0.16}\right)^{2.3}\right]^{1.22}},
\end{equation}
where $x=(\Omega_\odot/\Omega)(\tau_{\odot,\rm conv}/\tau_{\rm conv})$ is the Rossby number normalized to the solar value. Here, $\tau_{\rm conv}$ is the donor's convective turnover time, while $\Omega_\odot$ and $\tau_{\odot,\rm conv}$ are the corresponding solar values. We adopt $\Omega_\odot \approx 3\times10^{-6}\ \mathrm{s}^{-1}$ and $\tau_{\odot,\rm conv}\approx2.8\times10^6\ \mathrm{s}$. Finally, $u\equiv\Omega R_{\rm d}^{3/2}/\sqrt{GM_{\rm d}}$ is the ratio of the donor's equatorial rotational velocity to its Keplerian break-up velocity.

\subsubsection{The MB prescription of \citet{VI2019}}
The Convection And Rotation Boosted (CARB) MB prescription was developed to improve the agreement between predicted and observed mass-transfer rates in persistent NS LMXBs. It accounts for the dependence of magnetic field strength on the properties of the outer convective zone and the dependence of the Alfvén radius on stellar rotation. The corresponding AML rate is given by:
\begin{equation}
\label{eq:CARB}
\begin{aligned}
\dot{J}_{\mathrm{mb,carb}} = & -\frac{2}{3} |\dot{M}_{\mathrm{d,wind}}|^{-1/3} R_{\mathrm{d}}^{14/3} 
\left( v_{\mathrm{esc}}^2 + \frac{2 \Omega^2 R_{\mathrm{d}}^2}{K_{2}^2} \right)^{-2/3} \\
& \times \Omega_\odot {\rm B}_\odot^{8/3} \left( \frac{\Omega}{\Omega_\odot} \right)^{11/3} 
\left( \frac{\tau_{\mathrm{conv}}}{\tau_{\odot,\mathrm{conv}}} \right)^{8/3},
\end{aligned}
\end{equation}
where $v_{\rm esc}$ is the surface escape velocity of the donor, and $K_2=0.07$ is a dimensionless parameter calibrated from the MHD simulations of \citet{Reville2015}. It determines the importance of stellar rotation in modifying the Alfvén radius and hence the MB torque.

The classical MB prescriptions are motivated by the observed rotational spin-down of solar-type stars, as described by \citet{Skumanich1972}. We therefore adopt an initial donor mass of $1.0\,{\rm M}_{\odot}$ as the lower limit of our grid. In the evolved CV channel, mass transfer generally begins before the donor reaches the base of the red giant branch (BRGB). For MB to operate under the prescriptions considered here, the donor must have a radiative core and a convective envelope. Since more massive MS stars generally possess convective cores and radiative envelopes, we restrict the initial donor mass to $1.5\,{\rm M}_{\odot}$.

In \texttt{MESA}, it is assumed that MB starts to operate once the following criteria is satisfied. 
\begin{equation}
\label{eq:mb_condition}
10^{-6} \leq q_{\mathrm{conv,env}} \leq 0.99
\quad \mathrm{and} \quad
q_{\mathrm{conv,core}} \leq 0.01,
\end{equation}
where $q_{\mathrm{conv,env}}$ and $q_{\mathrm{conv,core}}$ denote the mass fractions of the convective envelope and convective core, respectively. For donors with a very thin convective envelope, magnetic field generation is expected to be inefficient, resulting in weaker MB. Following \citet{Podsiadlowski2002}, we reduce the MB strength by a factor:
\begin{equation}
\label{eq:mb_reduction}
f_{\mathrm{MB}} =
\begin{cases}
\exp\left(1-\dfrac{0.02}{q_{\mathrm{conv,env}}}\right) 
& q_{\mathrm{conv,env}} < 0.02, \\[6pt]
1  & q_{\mathrm{conv,env}} \geq 0.02.
\end{cases}
\end{equation}

We terminate the calculation of binary evolution when the system reaches an age of $13.7\,\mathrm{Gyr}$ or when the donor mass falls below $0.004\,{\rm M}_{\odot}$. The latter limit is chosen to ensure that our evolutionary tracks extend below the lowest observed donor masses of approximately $0.006\,{\rm M}_{\odot}$ in the AM CVn sample compiled by \citet{Green2025catalogue}. We also terminate the calculation when the CO WD mass reaches $1.38\,{\rm M}_{\odot}$, assuming that the system produces a Type Ia supernova (SN Ia) at this point. Following \citet{Chenhl2014}, we assume the system will enter CE evolution of the absolute mass-transfer rate exceeds $10^{-4}\,{\rm M}_{\odot}$. Following \citet{Belloni2023}, we classify a binary as an AM CVn system when the surface hydrogen mass fraction of the donor falls below $10^{-4}$ in our work.

\section{Results}
\label{sec:Results}
\subsection{Examples of binary evolution}
\label{subsec:Examples of binary evolution}
\begin{figure*}[ht!]
\centering
\includegraphics[width=\textwidth]{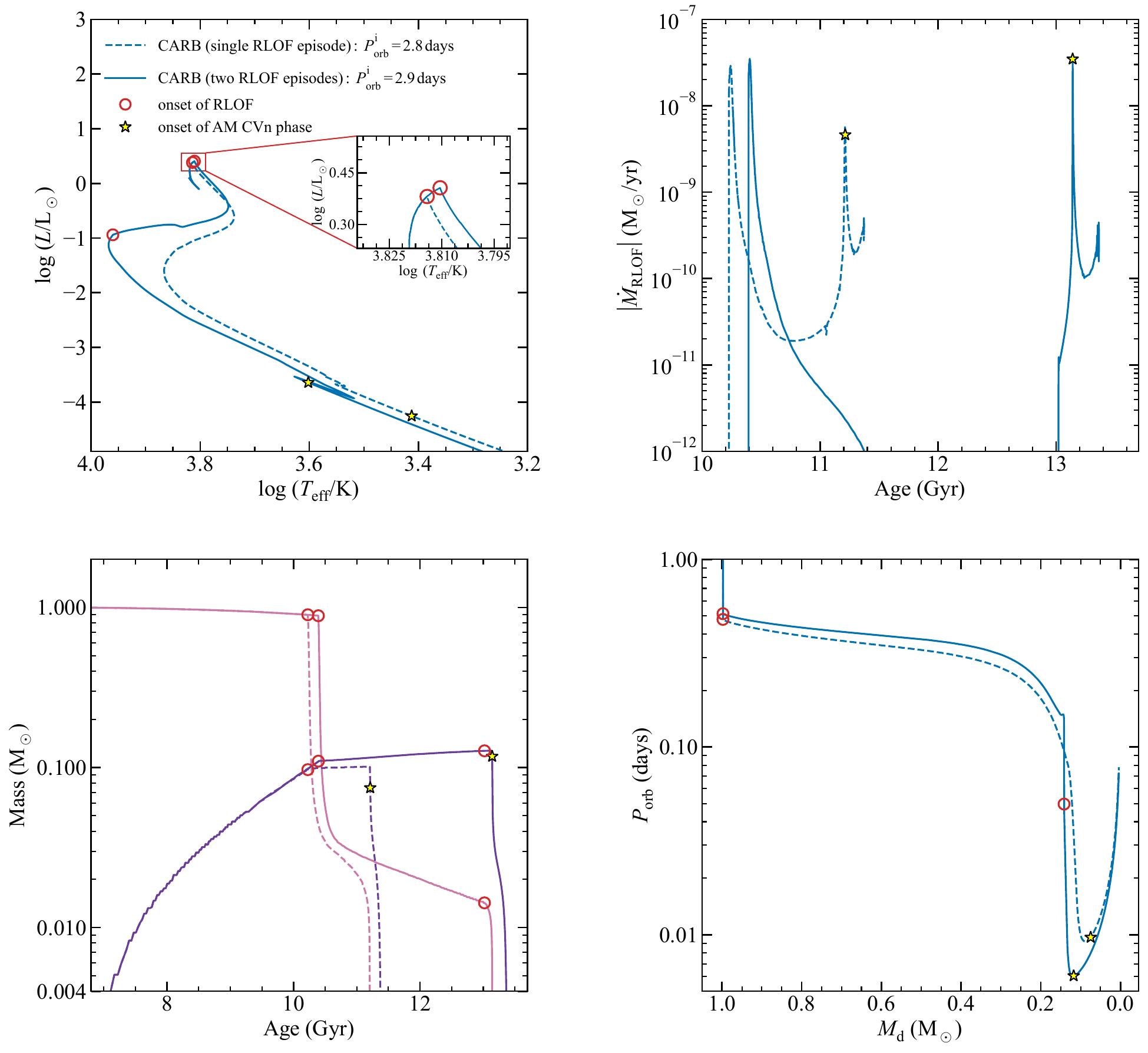}
   \caption{Representative evolutionary tracks of systems undergoing one or two RLOF episodes through CV channel, calculated using the CARB MB prescription. The dashed and solid curves represent systems undergoing one and two RLOF episodes, respectively. The corresponding initial parameters $(M_{\rm d}^{\rm i}, M_{\rm CO}^{\rm i}, P_{\rm orb}^{\rm i})$ for the dashed and solid lines are $(1.0\ {\rm M}_\odot, 1.1\ {\rm M}_\odot, 2.8\ {\rm days})$ and $(1.0\ {\rm M}_\odot, 1.1\ {\rm M}_\odot, 2.9\ {\rm days})$, respectively. The upper-left panel shows the evolution of donor stars in the Hertzsprung--Russell (HR) diagram, with an inset providing a magnified view of the region enclosed by the red rectangle. The upper-right panel shows the evolution of the mass-transfer rate as a function of time. The lower-left panel shows the evolution of the donor's envelope (pink) and core (purple) masses as a function of time. The lower-right panel shows the orbital period as a function of donor mass. The red open circles and yellow stars mark the onsets of RLOF and the AM CVn binary phase, respectively.
   }
      \label{tho1:evolution_track_solid}
\end{figure*}

In Fig. \ref{tho1:evolution_track_solid}, we show two representative evolutionary sequences leading to the formation of AM CVn systems through the CV channel with CARB MB. The dashed and solid lines represent sequences involving one and two phases of stable mass transfer, respectively. Both sequences have initial masses of $M_{\rm d}^{\rm i} = 1.0\,{\rm M}_\odot$ and $M_{\rm CO}^{\rm i} = 1.1\,{\rm M}_\odot$, with initial orbital periods of $P_{\rm orb}^{\rm i} = 2.8\,{\rm days}$ and $2.9\,{\rm days}$ for the dashed and solid lines, respectively.

In the first example, MB initially drives the orbital contraction of the binary system. At $t = 10.226\,{\rm Gyr}$, the MS star fills its Roche lobe near the end of its MS evolution and initiates stable mass transfer. At this point, the donor has exhausted its central hydrogen and developed a helium core of $M_{\rm He,core} \simeq 0.097\,{\rm M}_\odot$. During this phase, the binary becomes a CV. As the donor loses its envelope, the mass transfer rate decreases, while the orbit continues to shrink. When the orbital period decreases to a few hours, AML through GWR becomes dominant, driving further orbital contraction. The system evloves into an AM CVn binary at $t = 11.213\,{\rm Gyr}$, with an orbital period of $P_{\rm orb} = 13.95\,{\rm min}$, a donor mass of $M_{\rm d} = 0.0747\,{\rm M}_\odot$, and a surface hydrogen abundance of $X_{\rm H,surf} \simeq 7.11 \times 10^{-5}$. After this point, mass transfer widens its binary orbit due to the degeneration of the donor star. 

In the second example, MB also initially drives the orbital contraction of the binary system. At $t = 10.393\,{\rm Gyr}$, the donor fills its Roche lobe during the HG phase and initiates the first phase of stable mass transfer. At this point, the donor has exhausted its central hydrogen and developed a helium core of $M_{\rm He,core} \simeq 0.1096\,{\rm M}_\odot$. As in the first example, the CO WD accretes hydrogen-rich material from the donor, and the system enters a CV phase. At $t = 11.596\,{\rm Gyr}$, mass transfer ceases, and the system becomes a detached double WD binary with an orbital period of $P_{\rm orb} = 0.134\,{\rm days}$. At this point, the donor has a total mass of $M_{\rm d} = 0.1416\,{\rm M}_\odot$, with a helium core mass of $M_{\rm He,core} = 0.1185\,{\rm M}_\odot$ and an envelope mass of $M_{\rm env} = 0.0231\,{\rm M}_\odot$. Subsequently, AML through GWR drives further orbital contraction, causing the donor to fill its Roche lobe again at $t = 13.019\,{\rm Gyr}$, when $P_{\rm orb} \simeq 0.05\,{\rm days}$. This initiates the second phase of stable mass transfer, during which the CO WD accretes helium-rich material from the donor. The system eventually forms an AM CVn binary at $t = 13.14\,{\rm Gyr}$, with an orbital period of $P_{\rm orb} = 8.69\,{\rm min}$, a donor mass of $M_{\rm d} = 0.1184\,{\rm M}_\odot$, and a surface hydrogen abundance of $X_{\rm H,surf} \simeq 6.8 \times 10^{-5}$.

\subsection{Influence of different magnetic braking laws on binary evolution}
\label{subsec:influence of different magnetic braking}
\begin{figure*}[ht!]
\centering
\includegraphics[width=\textwidth]{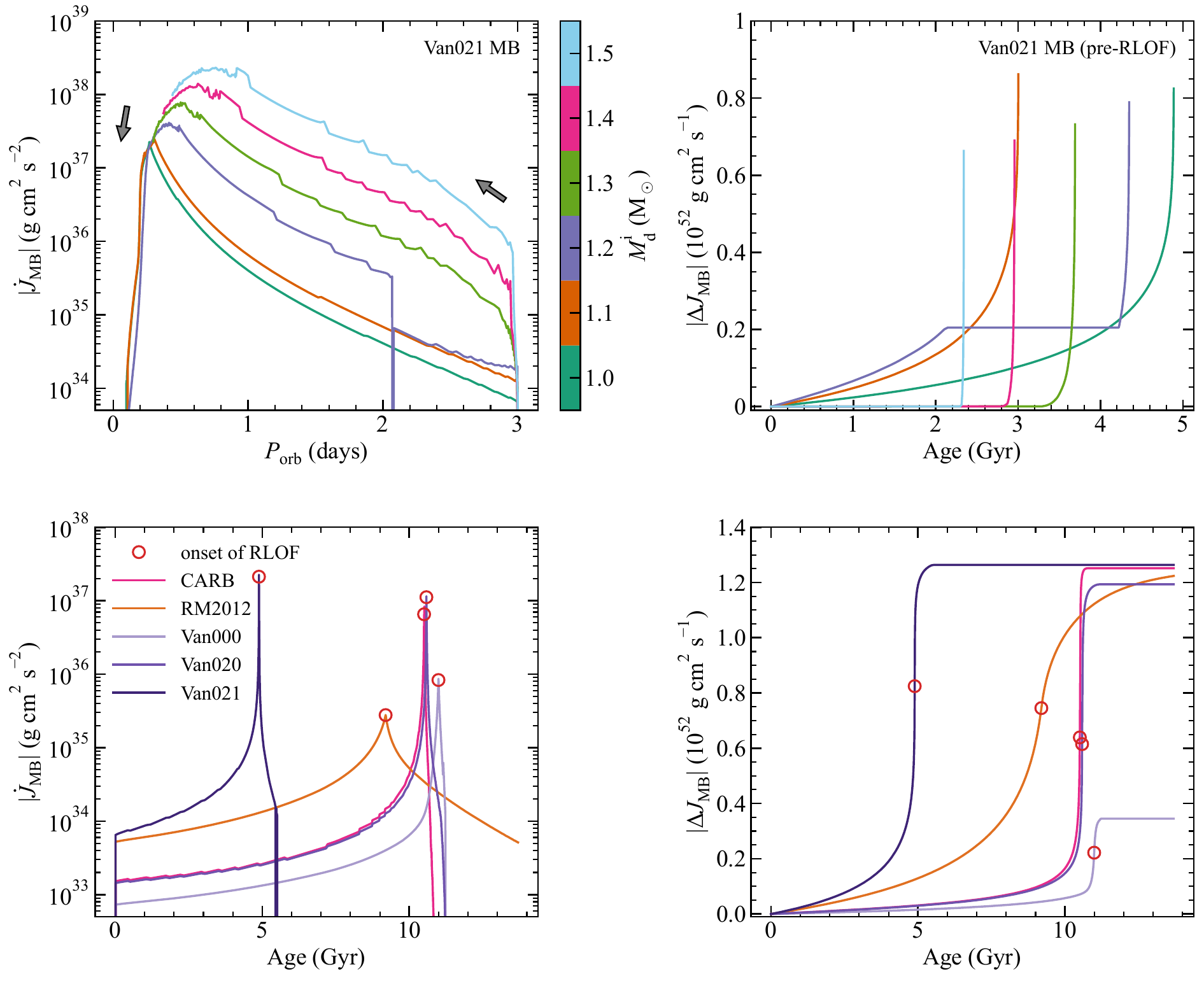}
   \caption{Effects of MB on binary evolution. The upper-left panel shows the evolution of the MB torque, $|\dot{J}_{\rm MB}|$, as a function of orbital period for the Van021 MB prescription. The initial CO WD mass and orbital period are fixed at $1.1\ {\rm M}_\odot$ and $3.0\ {\rm days}$, respectively, while the initial donor mass varies from $1.0$ to $1.5\ {\rm M}_\odot$ in steps of $0.1\ {\rm M}_\odot$. The gray arrows indicate the direction of evolution, and the color bar represents the initial donor mass. The upper-right panel shows the cumulative AML due to MB, $|\Delta J_{\rm MB}|$, up to the onset of RLOF as a function of stellar age for the same Van021 model sequence. The lower-left and lower-right panels compare the evolution of the MB torque, $|\dot{J}_{\rm MB}|$, and the cumulative AML due to MB, $|\Delta J_{\rm MB}|$, respectively, as functions of stellar age for five MB prescriptions. The initial parameters of the binary system in the two lower panels are $(M_{\rm d}^{\rm i}, M_{\rm CO}^{\rm i}, P_{\rm orb}^{\rm i}) = (1.0\ {\rm M}_\odot,\ 1.1\ {\rm M}_\odot,\ 3.0\ {\rm days})$. The red open circles in the two lower panels mark the onset of RLOF.}
      \label{tho2:DIFF_mb_compare_2x2}
\end{figure*}

The upper-left panel of Fig.~\ref{tho2:DIFF_mb_compare_2x2} shows the AML rate due to MB, $|\dot{J}_{\rm MB}|$, as a function of orbital period for the Van021 prescription, considering six initial MS donor masses ranging from $1.0$ to $1.5\,{\rm M}_\odot$ in steps of $0.1\,{\rm M}_\odot$. The initial CO WD mass and orbital period are fixed at $1.1\,{\rm M}_\odot$ and $3.0\,{\rm days}$, respectively. The upper-right panel shows the cumulative AML due to MB, $|\Delta J_{\rm MB}|$, up to the onset of RLOF as a function of stellar age for the same six binary systems. The lower-left and lower-right panels compare the evolution of the MB torque, $|\dot{J}_{\rm MB}|$, and the cumulative AML due to MB, $|\Delta J_{\rm MB}|$, respectively, as functions of stellar age for the five MB prescriptions. The initial parameters for these two panels are $(M_{\rm d}^{\rm i}, M_{\rm CO}^{\rm i}, P_{\rm orb}^{\rm i}) = (1.0\,{\rm M}_\odot, 1.1\,{\rm M}_\odot, 3.0\,{\rm days})$. The red open circles mark the onset of RLOF in the two lower panels. Here we do not show the results for the Matt2012 and Van241 MB prescriptions. The former produces MB that is too weak to form AM CVn systems, while the latter leads to mass-transfer rates exceeding $10^{-4}\ {\rm M}_\odot\ \mathrm{yr}^{-1}$ in most models. Hereafter we do not show any results for these two MB prescriptions. 

From the upper left panel of Fig.~\ref{tho2:DIFF_mb_compare_2x2}, we can find that, at a given orbital period, MB is generally stronger for binaries with a more massive donor; this holds for all MB prescriptions considered. For the $1.20\,{\rm M}_\odot$ donor, the MB torque changes abruptly at $P_{\rm orb} \sim 2.1$ d. This behaviour can be understood. At the early phase, the convective core of the donor is small, with a mass fraction $q_{\rm conv,core} \le 0.01$, and MB operates. As the core grows and $q_{\rm conv,core}$ exceeds 0.01, MB switches off. Continued evolution then brings core hydrogen exhaustion and the disappearance of the convective core; MB resumes and its torque rises steeply. During the MB turn-off phase, the orbital period does not change much.

This abrupt change in MB torque occurs only within a narrow range of initial donor masses around $1.2\ {\rm M}_\odot$. For the $1.0$ and $1.1\ {\rm M}_\odot$ models, the pp chain remains the dominant source of nuclear energy throughout most of the MS evolution. Their convective cores therefore remain very small or disappear entirely, and the adopted criterion for MB suppression is not triggered. As a result, these models do not exhibit similar abrupt changes in MB torque. In contrast, the $1.3$, $1.4$, and $1.5\ {\rm M}_\odot$ models already possess relatively large convective cores at the beginning of the MS phase, with $q_{\rm conv,core}>0.01$. MB is therefore suppressed until the convective core disappears. During this interval, AML due to GWR and ML is too weak to cause significant orbital evolution. Consequently, these models do not exhibit the distinct MB suppression and reactivation features seen in the $1.2\ {\rm M}_\odot$ models in the MB torque$-$orbital period diagrams.

The upper right panel shows that the cumulative AML before the onset of mass transfer increases as the donor mass rises from $1.0$ to $1.1\,{\rm M}_\odot$, and then decreases for more massive donors.

In the lower left and right panels of Fig.~\ref{tho2:DIFF_mb_compare_2x2}, we compare the evolution of the MB torque and the cumulative AML due to MB for five MB prescriptions, for the same binary system with initial parameters $(M_{\rm d}^{\rm i}, M_{\rm CO}^{\rm i}, P_{\rm orb}^{\rm i}) = (1.0\,{\rm M}_\odot, 1.1\,{\rm M}_\odot, 3.0\,{\rm days})$. Before the MB torque reaches its maximum, its magnitude generally increases in the order $\mathrm{Van000}<\mathrm{Van020}<\mathrm{CARB}<\mathrm{RM2012}<\mathrm{Van021}$. However, the cumulative AML at the end of the evolution follows a different order: $\mathrm{Van000}<\mathrm{Van020}<\mathrm{RM2012}<\mathrm{CARB}<\mathrm{Van021}$. In particular, CARB produces a larger cumulative AML than RM2012, despite its weaker MB torque during the early evolution. This difference reflects the dependence of the cumulative AML on both the strength and duration of MB throughout the evolution. As the donor evolves, changes in its stellar structure and the activation of MB affect the torque. Therefore, the overall contribution of MB to AML depends on its entire evolutionary history rather than its strength during the early stages alone.

\begin{figure*}[ht!]
\centering
\includegraphics[width=\textwidth]{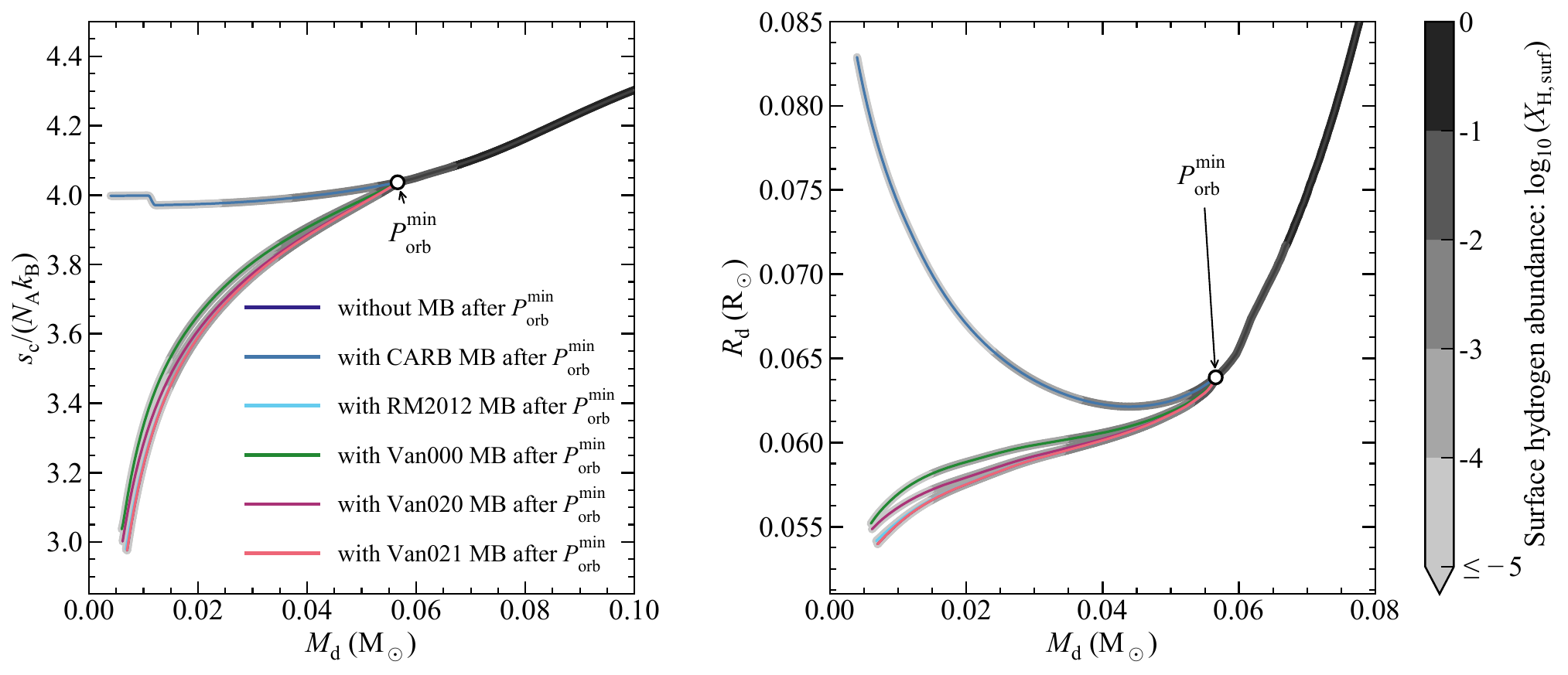}
   \caption{Effects of different MB prescriptions on donor evolution after the orbital-period minimum. The initial binary parameters are $(M_{\rm d}^{\rm i}, M_{\rm CO}^{\rm i}, P_{\rm orb}^{\rm i}) = (1.2\,{\rm M}_\odot, 1.0\,{\rm M}_\odot, 1.3\,{\rm days})$. The left panel shows the evolution of the donor's central entropy, $s_{\rm c}/(N_{\rm A}k_{\rm B})$, as a function of donor mass, $M_{\rm d}$, while the right panel shows the corresponding evolution of the donor radius, $R_{\rm d}$. The open circles and arrows mark the minimum orbital period, $P_{\rm orb}^{\min}$. The grayscale color bar indicates the logarithmic surface hydrogen mass fraction of the donor, $\log_{10}(X_{\rm H,surf})$. All models adopt the CARB MB prescription before reaching the orbital-period minimum, so their evolutionary tracks overlap during this phase. After the minimum, MB is either switched off or calculated using different prescriptions, as indicated by the line colors. The tracks of the models without MB and with Van021 MB after the orbital-period minimum nearly overlap.}
      \label{exp1:MB_all_post_Pmin}
\end{figure*}

To better understand the influence of MB on the evolution of AM CVn stars, we follow the evolution of a binary system with $M_{\rm d}^{\rm i} = 1.2\,{\rm M}_\odot$, $M_{\rm CO}^{\rm i} = 1.0\,{\rm M}_\odot$ and $P_{\rm orb}^{\rm i} = 1.3$ d, adopting the CARB prescription. After the minimum orbital period reaches, we model the rest evolution with different MB prescriptions and the results are shown in Fig.~\ref{exp1:MB_all_post_Pmin}. During the AM CVn phase, MB removes angular momentum faster than GW emission in the CARB model but more slowly in the other models. This leads to a higher entropy and larger radius at a given donor mass in the model with CARB MB.

\subsection{Initial parameter space}

\begin{figure*}[ht!]
\centering
\includegraphics[width=\textwidth]{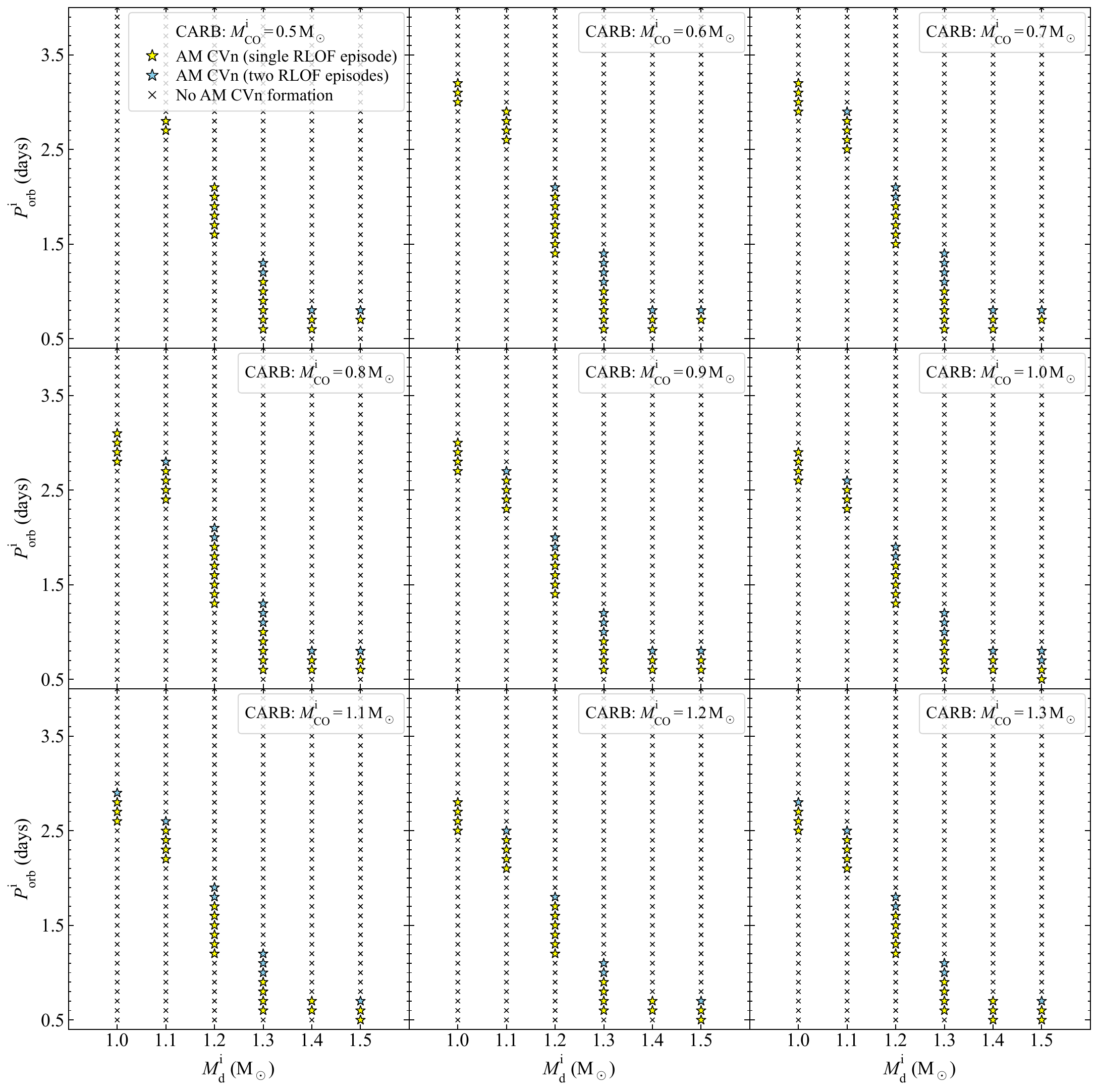}
   \caption{
   Initial parameter space for the formation of AM CVn systems under the CARB MB prescription. Each panel is for a different initial CO WD mass. Crosses mark systems that do not reach the AM CVn stage, while yellow and blue stars mark those that do so through the CV channel via one and two episodes of mass transfer, respectively (see Fig.~\ref{tho1:evolution_track_solid}).
   }
   \label{tho3:CARB_space}
\end{figure*}

In this section, we present the initial parameter spaces for AM CVn formation obtained with different MB prescriptions, as shown in Fig.~\ref{tho3:CARB_space} for the CARB prescription and in Figs.~\ref{tho3:RM2012_space}--\ref{tho3:Van021_space} for the other prescriptions in Appendix~\ref{app:initial_parameter_spaces}. In these plots, yellow stars indicate that these systems produce AM CVn binaries via one mass transfer episode (see the example denoted by the dashed line in Fig. \ref{tho1:evolution_track_solid}), and blue stars indicate that these systems produce AM CVn binaries via two mass transfer episodes (see the example denoted by the solid line in Fig. \ref{tho1:evolution_track_solid}). The black crosses indicate that these systems cannot evolve into AM CVn binaries. During the evolution of AM CVn binaries, the mass of the WD may reach the Chandrasekhar mass limit and explode as Type Ia supernovae, which are denoted by red symbols in some of the plots.

Two competing effects shape the initial parameter space for AM CVn formation. First, a more massive donor reaches the end of its MS phase with a larger radius and experiences stronger MB; this can extend the maximum initial period required for Roche-lobe contact, as is evident for the $1.1\,{\rm M}_\odot$ donor in Figs.~\ref{tho3:Van000_space} and \ref{tho3:Van021_space} compared with the $1.0\,{\rm M}_\odot$ case. Second, a more massive donor accumulates less AML before mass transfer begins, which acts in the opposite sense. The competition between these two effects sets the maximum initial period decreases at higher donor mass.

Moreover, we can find that the parameter spaces for different MB prescriptions can be also very different. In particular, the maximum initial orbital period allowing AM CVn formation varies with the adopted MB prescription. For the Van021 prescription, no AM CVn systems form with an initial CO WD mass of $1.30\,{\rm M}_\odot$, while only a few systems form with an initial CO WD mass of $0.50\,{\rm M}_\odot$. In contrast, the other MB prescriptions produce substantially more AM CVn systems at both initial CO WD masses.

\section{Discussion}
\label{sec:Discussions}

In this section, we confront our models with the observed AM CVn systems and assess which MB prescription reproduces their formation and evolution most faithfully. Specifically, we compare our evolutionary tracks with the data in five parameter planes: $P_{\rm orb}$--$M_{\rm d}$, $M_{\rm d}$--$R_{\rm d}$, $P_{\rm orb}$--$T_{\rm eff}$, $P_{\rm orb}$--$\dot{P}_{\rm orb}$ and $P_{\rm orb}$--$L_{\rm X}$. Finally, we discuss the implications of our results for binary population synthesis.

\subsection{Orbital period $-$ donor mass ($P_{\rm orb}-M_{\rm d}$) and donor mass $-$ donor radius ($M_{\rm d}-R_{\rm d}$)}

\citet{Green2025catalogue} compiled a catalogue of mass-transferring binaries with WD accretors and orbital periods shorter than 70 min. The catalogue includes 27 AM CVn systems with available mass estimates. We excluded HM Cnc because its mass ratio remains controversial \citep{Roelofs2010,Munday2023}. Among the remaining 26 systems, the mass ratios of 13 were derived from superhumps, 8 from eclipses, and 5 from spectroscopic or photometric observations. We generally adopted the values reported by \citet{Green2025catalogue}, except for two systems with superhump-based mass ratios, NSV 1440 and J0902+3819.

For NSV 1440, \citet{Green2025catalogue} adopted the mass ratio derived by \citet{Isogai2019} using the stage A superhump $\epsilon-q$ relation of \citet{Kato2013}. However, \citet{Isogai2019} assumed that the early superhump period was identical to the orbital period, introducing additional uncertainty because the two periods can differ slightly. We therefore recalculated the mass ratio using the orbital period measured by \citet{Aungwerojwit2025} from four months of Transiting Exoplanet Survey Satellite (TESS) observations, while retaining the method of \citet{Isogai2019}. The uncertainty was estimated by propagating the orbital-period uncertainty.

For J0902+3819, we found that the mass ratio $q=0.025\pm0.018$ listed by \citet{Green2025catalogue} differs from the value reported by its cited reference, \citet{Kato2014}, without any explanation for the discrepancy. We therefore adopted the original mass ratio $q=0.041\pm0.007$ derived by \citet{Kato2014} from stage A superhumps.

We also included two additional AM CVn systems, J0546+3843 and J1858-2024, for which \citet{Green2025catalogue} did not provide mass estimates. \citet{Chakraborty2024} estimated their component masses from the measured orbital-period derivatives, using a model of gravitational-wave-driven mass transfer that accounts for the donor's mass-radius response. Our final sample therefore contains 28 AM CVn systems.

For some systems, only the binary mass ratio is available, and the accretor mass must therefore be estimated. Based on observations of CV WDs, \citet{Pala2022} derived a mean WD mass of $0.81^{+0.16}_{-0.20}\,{\rm M}_\odot$. We adopt this value as the accretor mass for systems without direct mass measurements and use their mass ratios to estimate the corresponding donor masses ($M_{\rm d}$).

For systems without measured donor radii ($R_{\rm d}$), we estimate the donor radius using the $P_{\rm orb}-{\langle \rho_{\rm d} \rangle}$ relation for Roche-lobe-filling stars, as given by \citet{Faulkner1972} in their study of HZ 29,
\begin{equation}
\label{P-Rho relation}
P_{\rm orb}\sqrt{\langle \rho_{\rm d} \rangle}=3.83\times10^{4}\ {\rm s}\ {\rm g}^{1/2}\ {\rm cm}^{-3/2}.
\end{equation}

Specifically, we use the orbital period to estimate the mean donor density ($\langle\rho_{\rm d}\rangle$) and then calculate the volume-equivalent donor radius from the inferred donor mass and mean density, assuming spherical symmetry.

\begin{figure*}[!tp]
    \centering
    \includegraphics[
        width=\textwidth,
        height=0.92\textheight,
        keepaspectratio
    ]{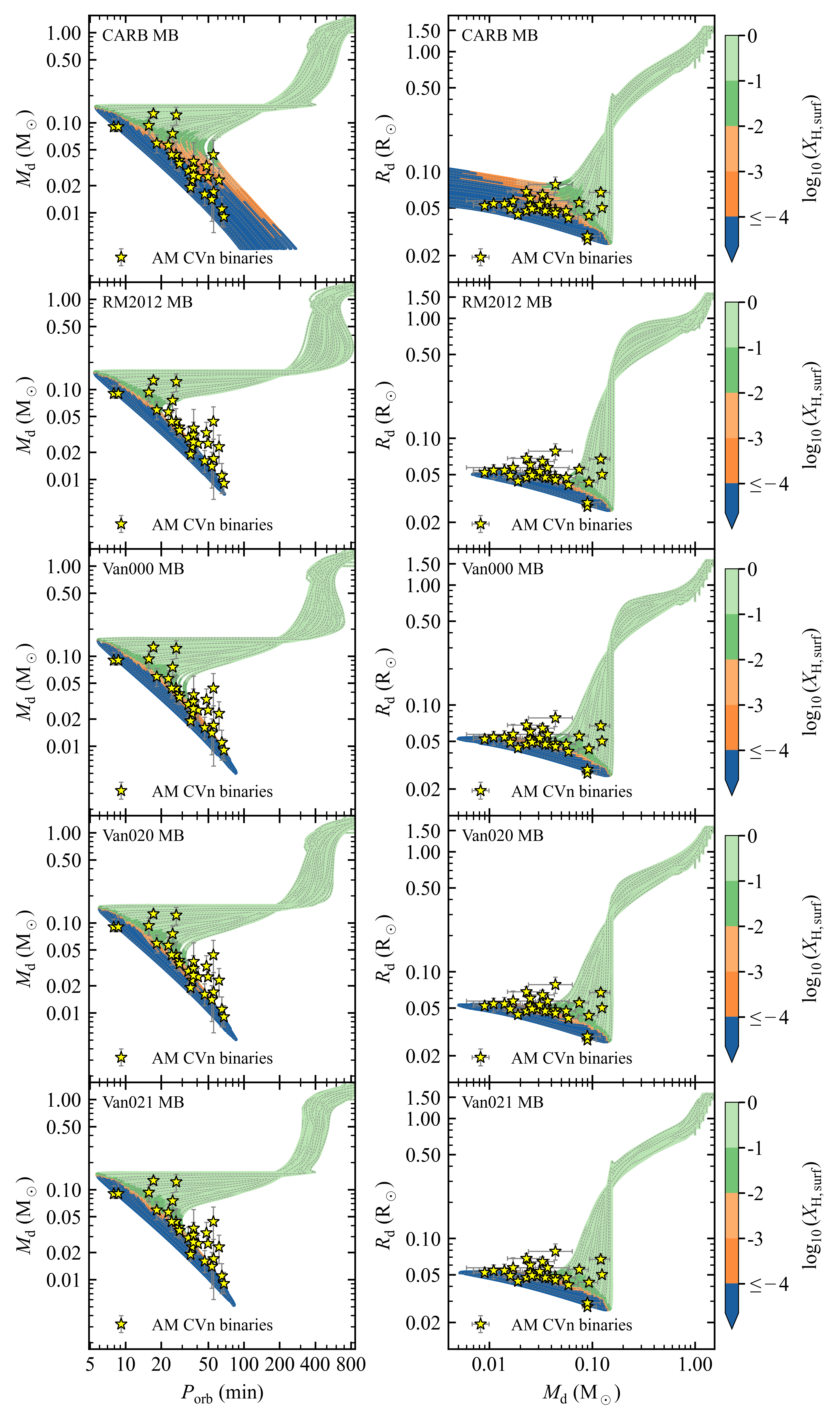}
    \caption{Comparison of evolution results under different MB prescriptions with observed $P_{\rm orb}$-$M_{\rm d}$ and $M_{\rm d}$-$R_{\rm d}$ relationship. Each panel shows the results obtained with a different MB prescription. The color bar on the right represents the logarithm of the donor star surface hydrogen abundance. Systems with $\log_{10}(X_\mathrm{H,surf}) \le -4$, corresponding to the blue part of the color scale, are observationally classified as AM CVn systems because hydrogen is no longer detectable.}
    \label{obs1:combine_mass_radius}
\end{figure*}

Fig.~\ref{obs1:combine_mass_radius} compares our theoretical predictions with the observational sample described above. The left panel shows the donor mass ($M_{\rm d}$) as a function of orbital period ($P_{\rm orb}$), while the right panel shows the donor radius ($R_{\rm d}$) as a function of donor mass ($M_{\rm d}$). The color bar indicates the surface hydrogen abundance of the donor stars. 

Compared with the other MB prescriptions, CARB covers substantially broader regions in both the $P_{\rm orb}$--$M_{\rm d}$ and $M_{\rm d}$--$R_{\rm d}$ planes. In particular, the region satisfying our adopted criterion for AM CVn formation, $\log_{10}(X_\mathrm{H,surf}) \le -4$, indicated in blue, is also considerably larger for CARB. In contrast, RM2012, Van000, Van020, and Van021 cover similar regions in both planes, with no significant differences among them. This is because the other MB prescriptions produce much weaker additional orbital AML than CARB after the orbital-period minimum. Consequently, these models have lower mass-transfer rates and longer mass-transfer timescales, allowing the donors to undergo greater thermal relaxation. As shown in Fig.~\ref{exp1:MB_all_post_Pmin}, the donors in these models experience a greater decrease in central entropy and have smaller radii at a given donor mass, whereas CARB maintains higher central entropy and larger donor radii. For a Roche-lobe-filling donor, a larger radius also corresponds to a longer orbital period. This explains why CARB covers broader regions in both the orbital period $-$ donor mass ($P_{\rm orb}-M_{\rm d}$) and donor mass $-$ donor radius ($M_{\rm d}-R_{\rm d}$) planes.

Furthermore, during the AM CVn phase the donor mass reaches at most $\approx 0.15\,{\rm M}_\odot$ and the orbital period falls to a minimum of $\approx 6$ min. Both values are governed chiefly by the WD masses in the detached phase (Fig.~\ref{tho1:evolution_track_solid}) and are therefore almost independent of the MB prescription.

\subsection{Orbital period $-$ donor effective temperature ($P_{\rm orb}-T_{\rm eff}$)}

\begin{figure*}[!tp]
    \centering
    \includegraphics[
        width=\textwidth,
        height=1.0\textheight,
        keepaspectratio
    ]{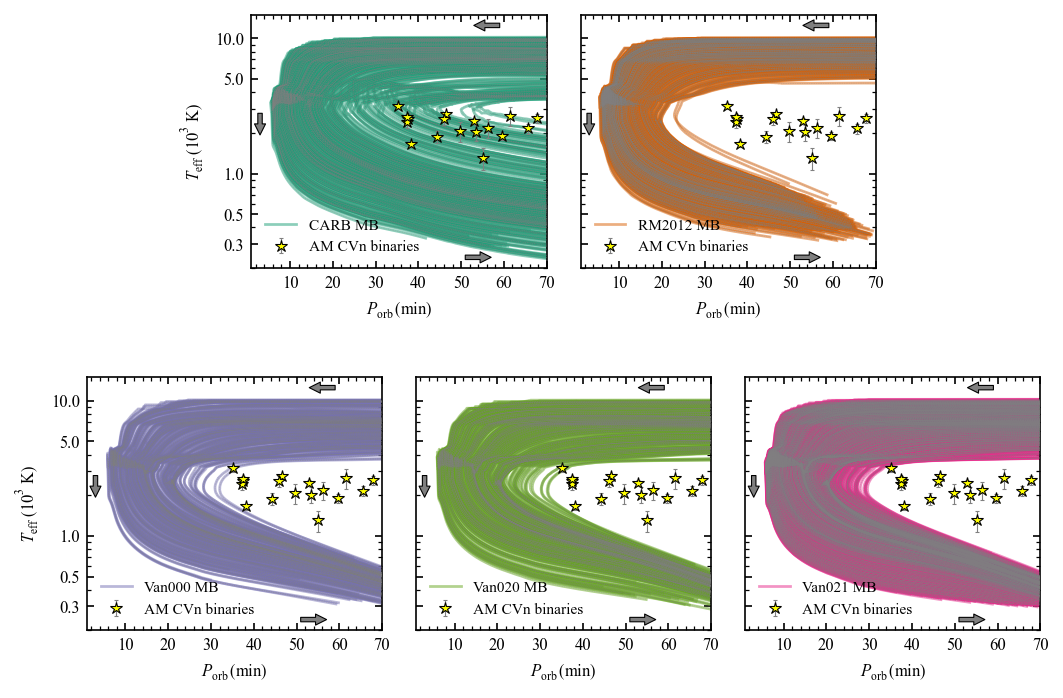}
    \caption{Comparison of evolution results under different MB models with observed $P_{\rm orb}-T_{\rm eff}$ relationship. Each panel shows the results obtained with a different MB prescriptions. The grey arrows indicate the direction of evolution, while the yellow star symbols mark the observed systems.}
    \label{obs2:combine_Teff}
\end{figure*}

\citet{Macrie2024} investigated the spectral energy distributions (SEDs) of 22 known AM CVn systems with orbital periods longer than 35 min using publicly available multi-band photometric data. They fitted the SEDs with two blackbody components and derived the temperatures of the hot and cool components for a subset of these systems. The infrared excess was interpreted as a possible contribution from the donor. In this work, we use the cool-component temperatures reported by \citet{Macrie2024} as tentative proxies for the donor effective temperatures.

Figure \ref{obs2:combine_Teff} shows the evolution of the donor effective temperature as a function of orbital period for different MB prescriptions. The yellow stars represent the observed systems, while the grey arrows indicate the direction of evolution along the model tracks. Curves of different colors correspond to different MB prescriptions. We find that the RM2012 prescription cannot reproduce the observed donor temperatures, while the Van000, Van020, and Van021 prescriptions can account for only a few systems. In contrast, the CARB prescription covers a substantially broader region of the parameter space and provides the best overall agreement with the observations, encompassing all the systems considered here.

This is because the CARB prescription produces stronger orbital AML, resulting in a higher mass-transfer rate. Consequently, the mass-loss timescale becomes much shorter than the donor's thermal timescale. The donor therefore has insufficient time to adjust its internal thermal structure during mass transfer phase, allowing it to retain a higher central temperature and larger radius. As a result, the CARB model predicts higher effective temperatures at a given orbital period, allowing it to cover a broader region of the $P_{\rm orb}$–$T_{\rm eff}$ plane.

\subsection{Orbital period $-$ orbital period derivative ($P_{\rm orb}-\dot{P}_{\rm orb}$)}

\begin{figure*}[!tp]
    \centering
    \includegraphics[
        width=\textwidth,
        height=1.0\textheight,
        keepaspectratio
    ]{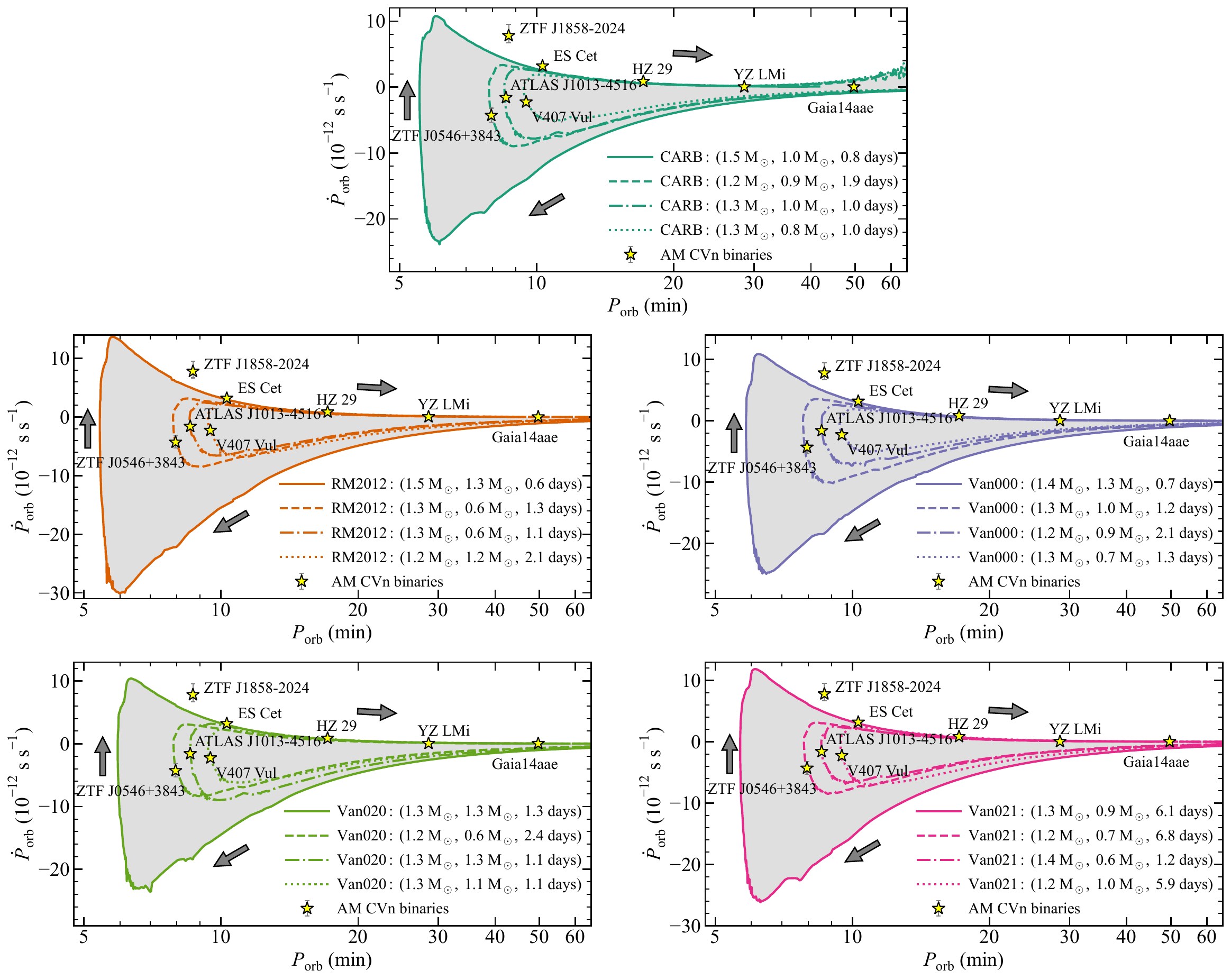}
    \caption{Evolutionary tracks for the different MB prescriptions compared with the observed $P_{\rm orb}$--$\dot{P}_{\rm orb}$ relation. Four representative evolutionary tracks are shown for each MB prescription. The three values in parentheses in the legend represent the initial donor mass, initial CO WD mass, and initial orbital period, respectively. Grey shaded regions mark the parameter space covered by each model, grey arrows the direction of evolution, and yellow stars the observed systems.}
    \label{obs3:combine_PdotP}
\end{figure*}

Historically, measurements of orbital period derivatives ($\dot{P}_{\rm orb}$) have been largely limited to the shortest-period ultracompact binaries with orbital periods below 20 min \citep{Green2026}. We compiled $\dot{P}_{\rm orb}$ measurements for six AM CVn systems in this period range: ES Cet \citep{de-Miguel2018}, ZTF J0546+3843 \citep{Chakraborty2024}, ATLAS J1013$-$4516 \citep{Chickles2026}, HZ 29 \citep{Smak2023}, ZTF J1858$-$2024 \citep{Chakraborty2024}, and V407 Vul \citep{Chakraborty2024}. For AM CVn systems with orbital periods longer than 20 min, observational constraints on $\dot{P}_{\rm orb}$ have only recently become available. \citet{Green2026} reported $\dot{P}_{\rm orb}$ measurements for two such systems, YZ LMi and Gaia14aae, which we also include in our analysis.

In Figure \ref{obs3:combine_PdotP}, we compare the evolutionary predictions of different MB prescriptions with these observations in the $P_{\rm orb}-\dot{P}_{\rm orb}$ plane. Different colors represent different MB prescriptions. We can find that all MB models can explain these observation very well. Compared with other MBs, the $\dot{P}_{\rm orb}$ in the models with CARB MB has a relative larger values at a given orbital period during the AM CVn phase.

\subsection{Orbital period $-$ X-ray luminosity ($P_{\rm orb}-L_{\rm X}$)}

\citet{Begari2023} investigated the relation between X-ray luminosity and orbital period in AM CVn systems using archival observations from Chandra ($0.5-7\ {\rm keV}$), XMM-Newton ($0.2-12\ {\rm keV}$), and Swift ($0.3-10\ {\rm keV}$). They compiled X-ray luminosities for a large sample of AM CVn systems. We adopt these measurements for comparison with our theoretical models.

To estimate the X-ray luminosities of our theoretical models, we follow the prescription of \citet{Nelemans2004}. This approach distinguishes between systems with an accretion disk and direct-impact systems without a disk. In the latter case, the accretion stream strikes the accretor directly and heats a small region of its surface. Assuming that the entire accretion luminosity is emitted as blackbody radiation from this region, the corresponding temperature $T_{\rm BB}$ is given by

\begin{equation}
\label{eq:direct-impact}
\left(\frac{T_{\rm BB}}{{\rm T}_\odot}\right)^4=
\frac{1}{f} (\frac{R_{\rm CO}}{{\rm R}_\odot})^{-2} (\frac{L_{\rm acc}}{{\rm L}_\odot}),
\end{equation}
where ${\rm T}_\odot$, ${\rm R}_\odot$, and ${\rm L}_\odot$ are the solar effective temperature, radius, and luminosity, respectively. $R_{\rm CO}$ is the radius of the accretor and $L_{\rm acc}$ is tha accretion luminosity. Here, $f$ is the fraction of the accretor's surface area from which the radiation is emitted. Following \citet{Nelemans2004}, we adopt $f=10^{-3}$, consistent with the observed X-ray emission from V407 Vul \citep{Marsh2002}. The accretion luminosity is given by

\begin{equation}
\label{eq:Lacc}
L_{\rm acc}
=
{\rm G} M_{\rm CO} |\dot{M}_{\rm RLOF}|
\left(
\frac{1}{R_{\rm CO}}
-
\frac{1}{R_{\rm L1}}
\right)
\ {\rm erg\ s^{-1}},
\end{equation}
where $\rm G$ is the gravitational constant; $M_{\rm CO}$ and $R_{\rm CO}$ are the mass and radius of the accretor, respectively; $|\dot{M}_{\rm RLOF}|$ is the mass-transfer rate, and $R_{\rm L1}$ is the distance from the inner Lagrangian point ($L_1$) to the centre of the accretor.

For systems with an accretion disk, \citet{Nelemans2004} assumed that the X-ray emission originates from the boundary layer between the inner disk and the accretor. Following \citet{Pringle1977}, they assumed that half of the accretion luminosity is radiated by the boundary layer. The corresponding boundary-layer temperature $T_{\rm BL}$ is given by \citep{Pringle1977}

\begin{equation}
\label{eq:disk}
T_{\rm BL}
=
5\times10^{5}
\left(
\frac{|\dot{M}_{\rm RLOF}|}
     {10^{18}\ {\rm g\ s^{-1}}}
\right)^{2/9}
\left(
\frac{M_{\rm CO}}
     {{\rm M}_\odot}
\right)^{1/3}
\left(
\frac{R_{\rm CO}}
     {5\times10^{8}\ {\rm cm}}
\right)^{-7/9}
\ {\rm K}.
\end{equation}

In our binary evolution calculations, the accretor is treated as a point mass. We therefore estimate its radius using Eggleton's zero-temperature mass-radius relation, as given by \citet{Verbunt1988}:
\begin{equation}
\label{eq:M-R}
\begin{aligned}
\frac{R_{\rm CO}}{{\rm R}_\odot}
=0.0114
\left[\left(\frac{M_{\rm CO}}{M_{\rm Ch}}\right)^{-2/3}
-
\left(\frac{M_{\rm CO}}{M_{\rm Ch}}\right)^{2/3}\right]^{1/2}
\\
\times
\left[
1+3.5\left(\frac{M_{\rm CO}}{M_{\rm p}}\right)^{-2/3}
+
\left(\frac{M_{\rm CO}}{M_{\rm p}}\right)^{-1}\right]^{-2/3},
\end{aligned}
\end{equation}
where $M_{\rm Ch}=1.44\ {\rm M}_\odot$ and $M_{\rm p}=0.00057\ {\rm M}_\odot$.

Using the estimated accretor radius, we determine the accretion mode following the criterion of \citet{Nelemans2001}, based on the ballistic-stream calculations of \citet{Lubow1975}. Direct-impact accretion occurs when the minimum distance between the accretion stream and the centre of the accretor is smaller than or equal to the accretor radius; otherwise, an accretion disk forms. We find that all our theoretical models undergo disk accretion. This result may partly reflect the adopted zero-temperature mass-radius relation, which can underestimate the radius of a CO WD when finite-temperature effects are important.

We therefore use the boundary-layer temperature $T_{\rm BL}$ to calculate the X-ray luminosities of our models. Assuming blackbody emission from the boundary layer, the fraction of the bolometric luminosity emitted within a given X-ray energy band is
\begin{equation}
\begin{aligned}
\varepsilon_{\rm Band}(E_1,E_2;T)
=
\frac{
\displaystyle \int_{E_1}^{E_2}
\frac{E^3}{e^{E/k_{\rm B}T}-1}\,dE
}{
\displaystyle \int_{0}^{\infty}
\frac{E^3}{e^{E/k_{\rm B}T}-1}\,dE
}
\\=
\frac{15}{\pi^4}
\int_{x_1}^{x_2}
\frac{x^3}{e^x-1}\,dx,
\qquad
x \equiv \frac{E}{k_{\rm B}T},
\label{eq:bb_fraction}
\end{aligned}
\end{equation}
where $E_1$ and $E_2$ are the lower and upper limits of the adopted X-ray band, $E$ is the photon energy, $k_{\rm B}$ is the Boltzmann constant, and $x_i=E_i/(k_{\rm B}T)$ for $i=1,2$. In our calculations, $T=T_{\rm BL}$.

Finally, the X-ray luminosity within the adopted energy band is calculated as
\begin{equation}
\label{eq:Lx-disk}
L_{\rm X}^{\rm disk}
=
\frac{1}{2}
L_{\rm acc}\,
\varepsilon_{\rm Band}(E_1,E_2;T_{\rm BL}).
\end{equation}

\begin{figure*}[!tp]
    \centering
    \includegraphics[
        width=\textwidth,
        height=1.0\textheight,
        keepaspectratio
    ]{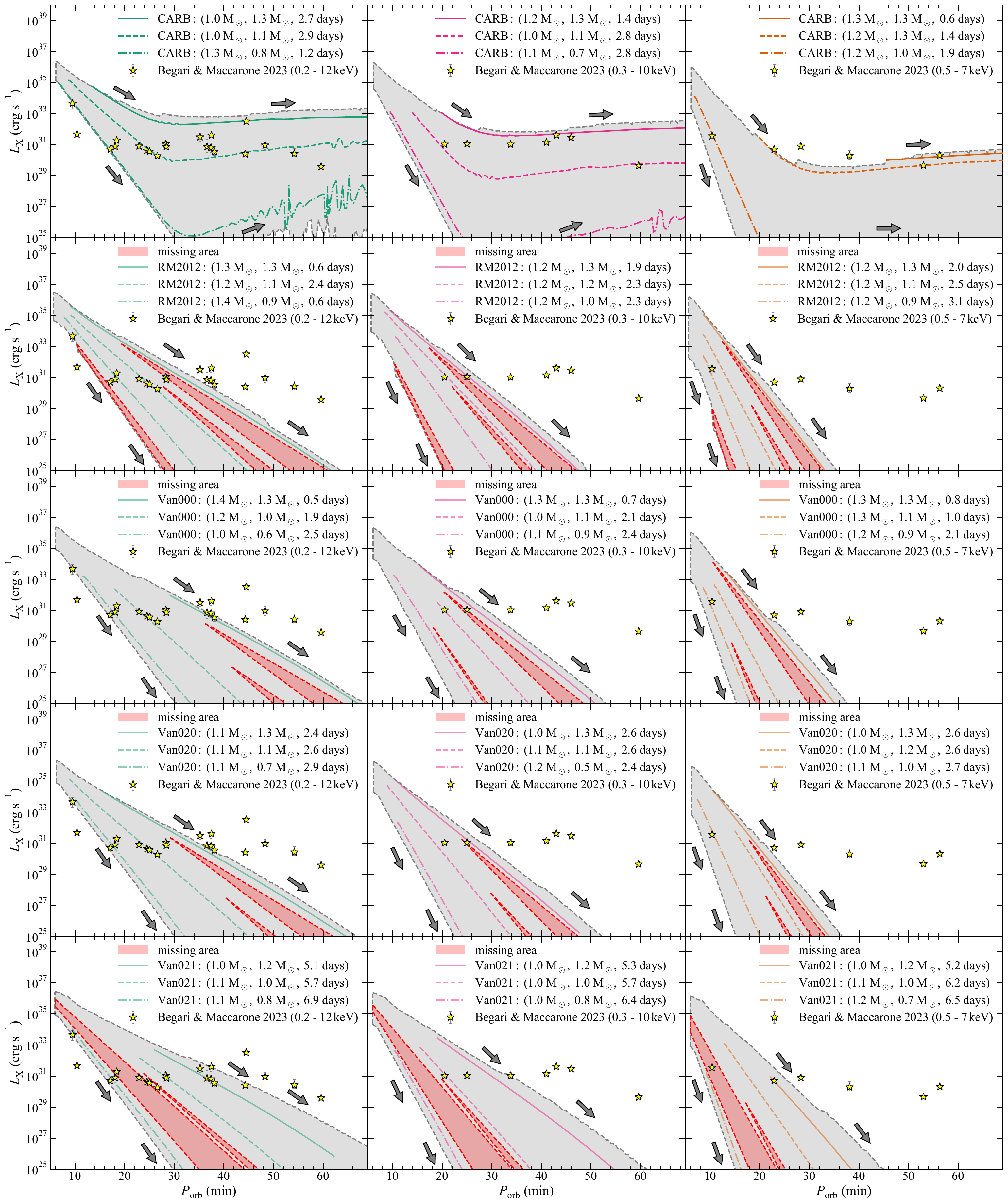}
    \caption{Comparison of the theoretical $P_{\rm orb}-L_{\rm X}$ relations predicted by different MB prescriptions with observations of AM CVn systems. From top to bottom, the rows correspond to the CARB, RM2012, Van000, Van020, and Van021 prescriptions. From left to right, the columns correspond to the X-ray energy bands of $0.2-12$, $0.3-10$, and $0.5-7$ keV, respectively. In each panel, three representative evolutionary tracks are shown with different line styles, with initial parameters defined as in Fig.\ref{obs3:combine_PdotP}. The grey shaded regions show the parameter space covered by the evolutionary models, while the grey arrows indicate the direction of evolution along the model tracks. The yellow stars represent the observed AM CVn systems in the corresponding energy bands. The red shaded regions in the RM2012, Van000, Van020, and Van021 panels indicate the regions not covered by our models.}
    \label{obs4:combine_X-Ray_all_MB_5x3}
\end{figure*}

Figure~\ref{obs4:combine_X-Ray_all_MB_5x3} compares the theoretical X-ray luminosity$-$orbital period relations predicted by different MB prescriptions with observations of AM CVn systems. Each row corresponds to a different MB prescription, with three panels showing different X-ray energy bands. The grey arrows indicate the direction of evolution along the model tracks, while the yellow stars represent the observed systems. All evolutionary tracks shown in the figure correspond to the orbital expansion phase after the orbital-period minimum. Compared with other prescriptions, the CARB model covers a broader region of the $P_{\rm orb}-L_{\rm X}$ plane in all three energy bands and provides better agreement with the observations. The broader region covered by the CARB model in the $P_{\rm orb}-L_{\rm X}$ plane can be attributed to its higher mass-transfer rates. After the orbital-period minimum, the CARB prescription predicts higher mass-transfer rates than the other MB prescriptions.

Unlike the CARB model, the RM2012, Van000, Van020, and Van021 models show regions not covered by the theoretical predictions, as indicated by the red shaded areas. For many evolutionary sequences with certain initial CO WD masses, the helium-layer growth rate ($\dot{M}_{\mathrm{He}}$) remains below the minimum threshold specified by \citet{Kato2004} for the corresponding WD mass. Below this threshold, we assume that all accreted helium is lost through strong winds, preventing the CO WD from gaining mass. This limits the range of accretor masses reached by these models and contributes to the gaps in the theoretical distributions in the $P_{\rm orb}-L_{\rm X}$ plane.

\subsection{Implications for binary population synthesis}
BPS is a powerful tool for predicting the formation rates, space densities and population properties of AM CVn systems \citep[e.g.][]{Nelemans2001,Nelemans2004,Podsiadlowski2003,Liu-W-M2022}. Such predictions, however, rest on several uncertain assumptions about binary evolution. Our calculations yield the initial parameter space for AM CVn formation through the CV channel separately for each MB prescription, and this space differs markedly between prescriptions. The predicted formation rates and the relative contribution of the CV channel may therefore be sensitive to the adopted MB prescription. Because the parameter space for CARB is larger than that of Van000 (i.e. the standard MB prescription), the CV channel may contribute more than earlier studies inferred. 

The local space density of AM CVn systems provides a stringent observational constraint on BPS predictions. Early BPS calculations predicted local space densities of $(0.4$--$1.7)\times10^{-4}\,\mathrm{pc}^{-3}$ \citep{Nelemans2001}, whereas subsequent surveys found values $1$--$2$ orders of magnitude lower: $(1$--$3)\times10^{-6}\,\mathrm{pc}^{-3}$ from SDSS \citep{Roelofs2007}, $(5\pm3)\times10^{-7}\,\mathrm{pc}^{-3}$ \citep{Carter2013}, and $(5.5\pm3.7)\times10^{-7}\,\mathrm{pc}^{-3}$ from eROSITA and Gaia \citep{Rodriguez2025}. This discrepancy calls for a new BPS model of AM CVn binaries, in light of the recent progress in the study of these systems.

Our results may help improve future BPS predictions, as they provide the evolutionary outcomes and detailed evolutionary tracks over a range of initial binary parameters and MB prescriptions. Beyond setting the initial conditions for AM CVn formation, the choice of MB prescription also governs the subsequent mass-transfer rates and evolutionary timescales, and hence the time a system spends at a given orbital period and its observable properties. Incorporating our results into BPS calculations would therefore allow the effect of MB on the predicted formation rates, space densities and observable distributions of AM CVn systems to be assessed.

Quantitative predictions will nonetheless require realistic progenitor distributions, star formation histories and assumptions about the earlier binary evolution, in particular CE evolution. Such calculations would also help constrain the contribution of the CV channel to the total AM CVn population. Since MB also affects the formation of CO WD--MS binaries, the immediate progenitors of AM CVn systems, the non-standard MB prescriptions must be implemented in BPS codes such as \texttt{BSE} \citep{Hurley2000,Hurley2002}.

\section{Conclusions}
\label{sec:Conclusions}

In this work we have modelled the formation and evolution of AM CVn binaries under different MB prescriptions and examined the role of MB in the CV channel. Using the stellar evolution code \texttt{MESA}, we computed binary evolutionary sequences with initial donor masses of $1.0$--$1.5\,{\rm M}_\odot$, initial CO WD masses of $0.5$--$1.3\,{\rm M}_\odot$ and initial orbital periods of $0.5$--$8.0$ d. We adopted the MB prescriptions of \citet{Rappaport1983}, \citet{Reiners2012}, \citet{Matt2012}, \citet{Van2019} and \citet{VI2019}, together with four variants of the Van2019 prescription. We examined their effects on binary evolution and compared the theoretical predictions with the observations in the $P_{\rm orb}$--$M_{\rm d}$, $M_{\rm d}$--$R_{\rm d}$, $P_{\rm orb}$--$T_{\rm eff}$, $P_{\rm orb}$--$\dot{P}_{\rm orb}$ and $P_{\rm orb}$--$L_{\rm X}$ planes. Our main conclusions are as follows.

\begin{enumerate}

\item The initial parameter space for AM CVn formation depends strongly on the adopted MB prescription. The MB of \citet{Matt2012} is too weak to produce AM CVn systems within our grid, whereas the Van2019 prescription with $(\beta,\xi,\alpha)=(2,4,1)$ generally yields mass-transfer rates above the threshold adopted for CE evolution. For the remaining prescriptions, the maximum initial orbital period for AM CVn formation varies with initial donor mass in a prescription-dependent way.

\item MB strongly affects the donor evolution after the orbital-period minimum. Compared with the other prescriptions, CARB drives stronger orbital AML and higher mass-transfer rates, and thereby prevents the donor from relaxing thermally. The donor therefore retains a higher central entropy and a larger radius at a given donor mass.

\item The CARB model covers broader regions in both the $P_{\rm orb}$--$M_{\rm d}$ and $M_{\rm d}$--$R_{\rm d}$ planes. It also predicts higher donor effective temperatures at a given orbital period, in better agreement with the values inferred from the observed spectral energy distributions.

\item The CARB prescription covers a broader region in the $P_{\rm orb}$--$L_{\rm X}$ plane than the other prescriptions in all three X-ray bands considered, again in better agreement with the observations. By contrast, the other MB prescriptions leave substantial parts of the plane unpopulated.

\item During the AM CVn phase, the orbital period derivative at a given orbital period is larger in the CARB model than for the other prescriptions. All five prescriptions, however, reproduce the observed $P_{\rm orb}$--$\dot{P}_{\rm orb}$ relation well.

\item  Overall, our results demonstrate that the adopted MB prescription plays a crucial role in determining both the formation conditions and subsequent evolution of AM CVn systems through the evolved CV channel. Among the prescriptions considered, CARB provides the best overall agreement with the observed donor properties and X-ray luminosities under our adopted assumptions.

\end{enumerate}

%%%%%%%%%%%%%%%%%%%%%%%%%%%%%%%%%%%%%%%%%%%%%%%%%%%%%%%%%%%%%%
\begin{acknowledgements}

This work is supported by the National Natural Science Foundation of China (grant Nos.~12288102, 12125303, 12333008, 12422305, 12473033), the National Key R\&D Program of China (grant Nos.~2021YFA1600400/401, 2021YFA1600403), the Strategic Priority Research Program of the Chinese Academy of Sciences (grant No.~XDB1160201), the Yunnan Fundamental Research Project (grant Nos.~202401BC070007, 202601CJ070008), the CAS Project for Young Scientists in Basic Research (grant No.~YSBR-148), the International Centre of Supernovae (ICESUN), Yunnan Key Laboratory of Supernova Research (grant No.~202505AV340004), the Yunnan Revitalization Talent Support Program---Science \& Technology Champion Project (grant No.~202305AB350003), the Young Talent Project of Yunnan Revitalization Talent Support Program, the Yunnan Revitalization Talent Support Program ``YunLing Scholar'' Project, and the New Cornerstone Science Foundation through the \mbox{XPLORER PRIZE}.

I used ChatGPT (OpenAI) and DeepSeek to assist with English language editing and the development of Python scripts for data visualization. I independently conducted and verified all scientific analyses, interpretations, and conclusions.

\end{acknowledgements}

% Please note that we have included the references below in
% order to compile the document, but we ask you to:
\bibliographystyle{bibtex/aa}
\bibliography{bibtex/references}

% ==========================================================
% Appendix A
% ==========================================================

\begin{appendix}

\onecolumn

\section{Initial parameter spaces under different MB prescriptions}
\label{app:initial_parameter_spaces}

\begin{figure*}[ht!]
    \centering
    \includegraphics[width=\textwidth]{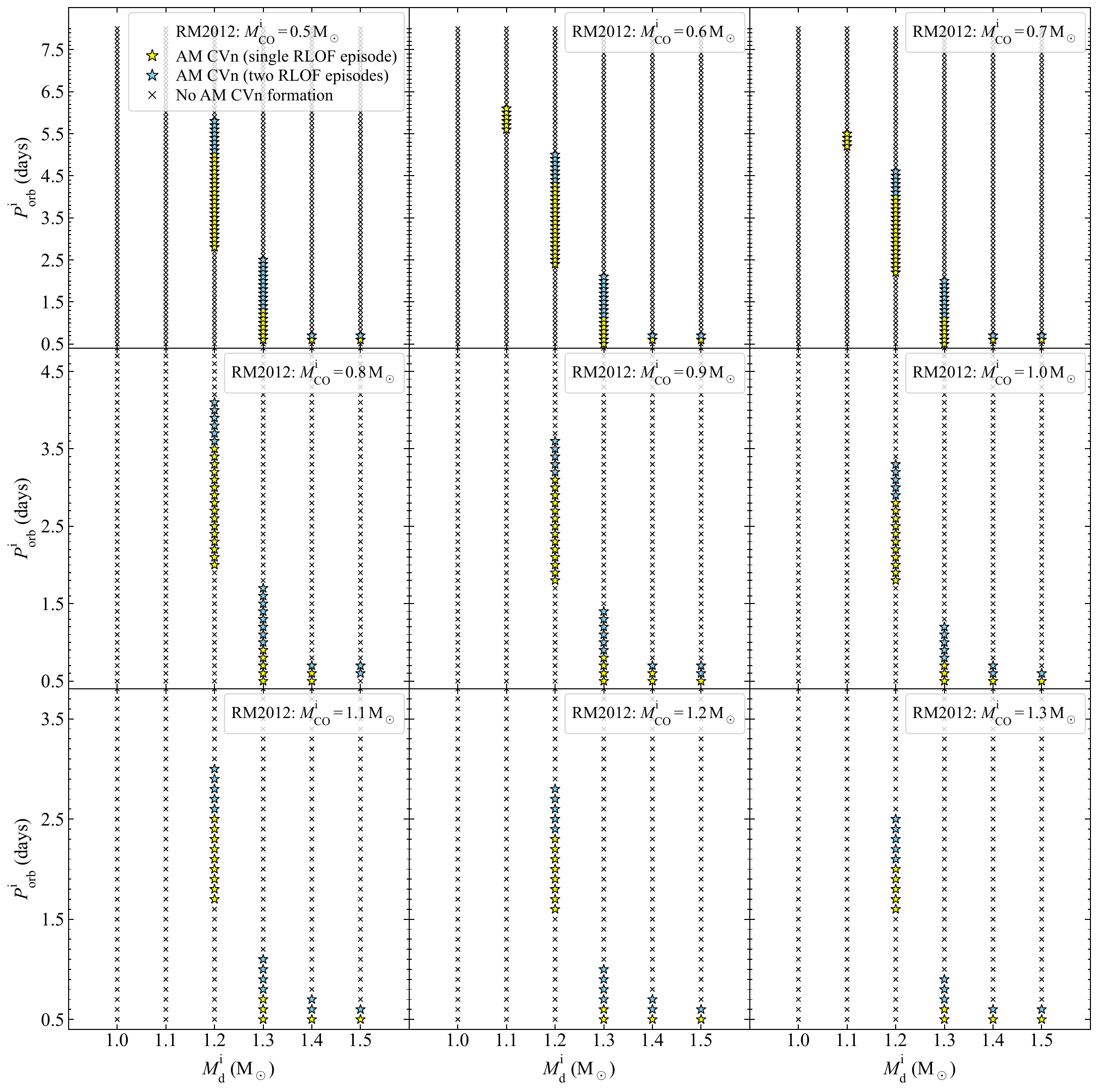}
    \caption{
    Initial parameter space for the formation of AM CVn systems under the RM2012 MB prescription. The symbols have the same meaning as in Fig.~\ref{tho3:CARB_space}.
    }
    \label{tho3:RM2012_space}
\end{figure*}

\begin{figure*}[ht!]
    \centering
    \includegraphics[width=\textwidth]{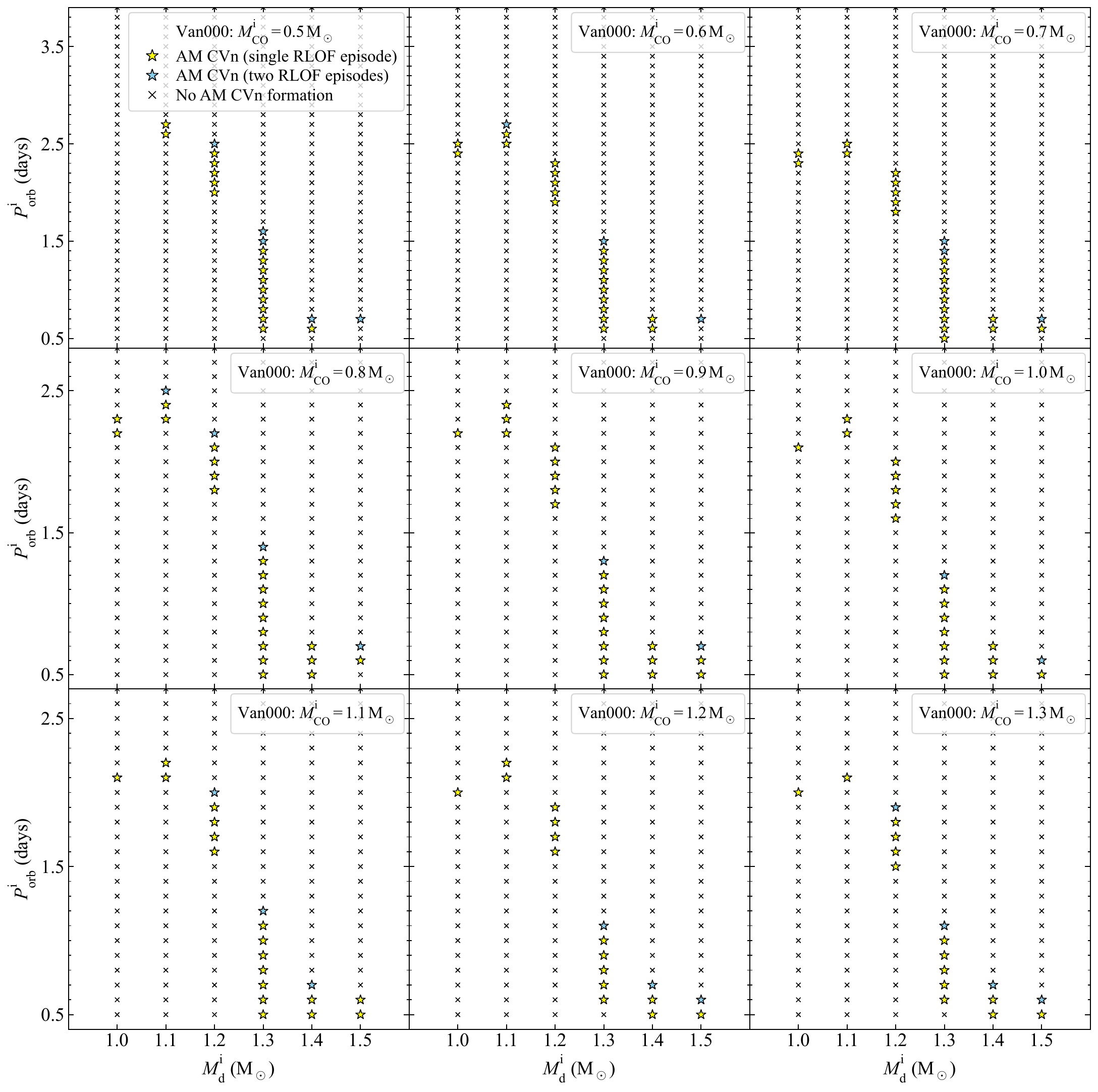}
    \caption{
    Initial parameter space for the formation of AM CVn systems under the Van000 MB prescription. The symbols have the same meaning as in Fig.~\ref{tho3:CARB_space}.
    }
    \label{tho3:Van000_space}
\end{figure*}

\begin{figure*}[ht!]
    \centering
    \includegraphics[width=\textwidth]{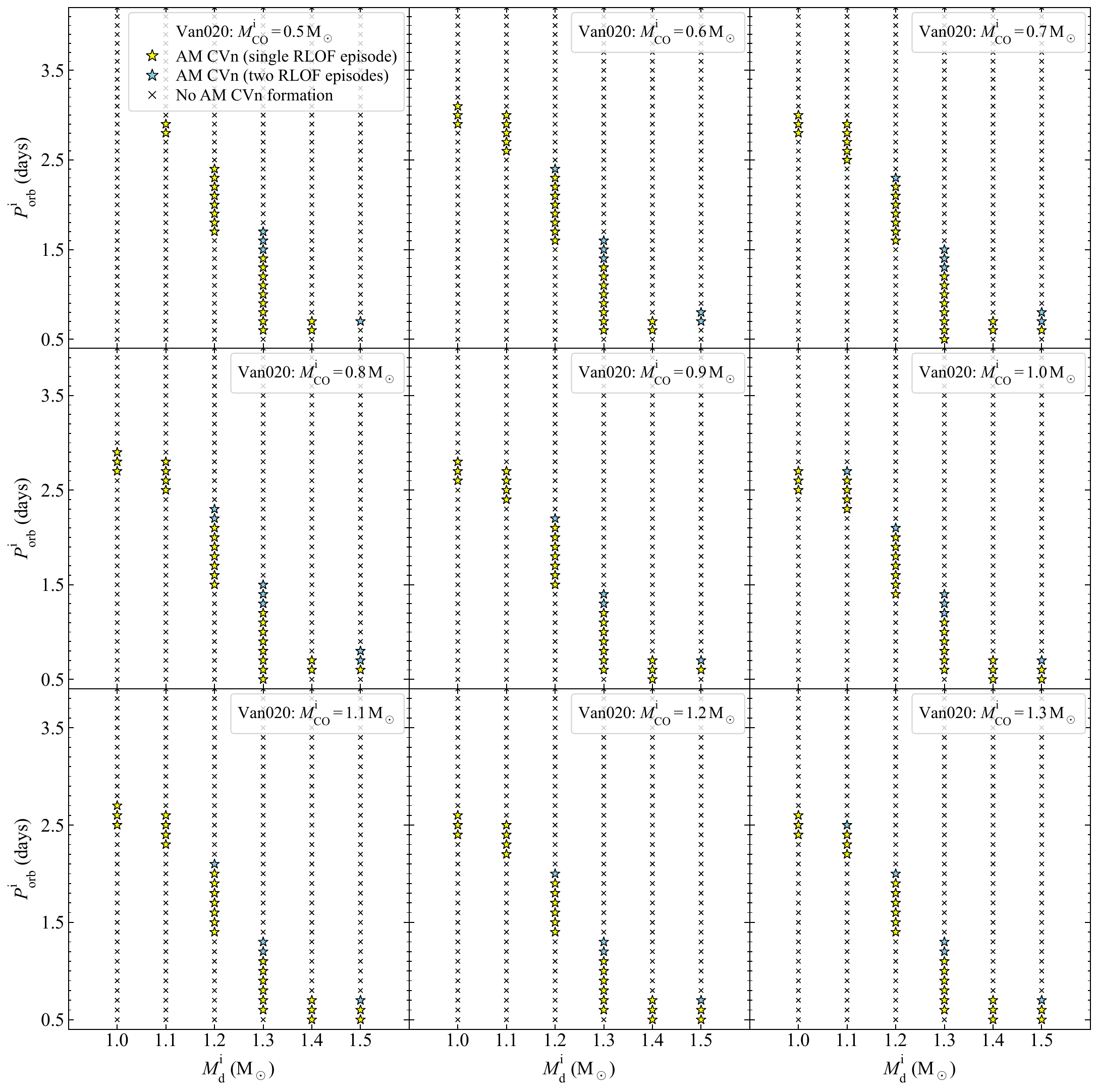}
    \caption{
    Initial parameter space for the formation of AM CVn systems under the Van020 MB prescription. The symbols have the same meaning as in Fig.~\ref{tho3:CARB_space}.
    }
    \label{tho3:Van020_space}
\end{figure*}

\begin{figure*}[ht!]
    \centering
    \includegraphics[width=\textwidth]{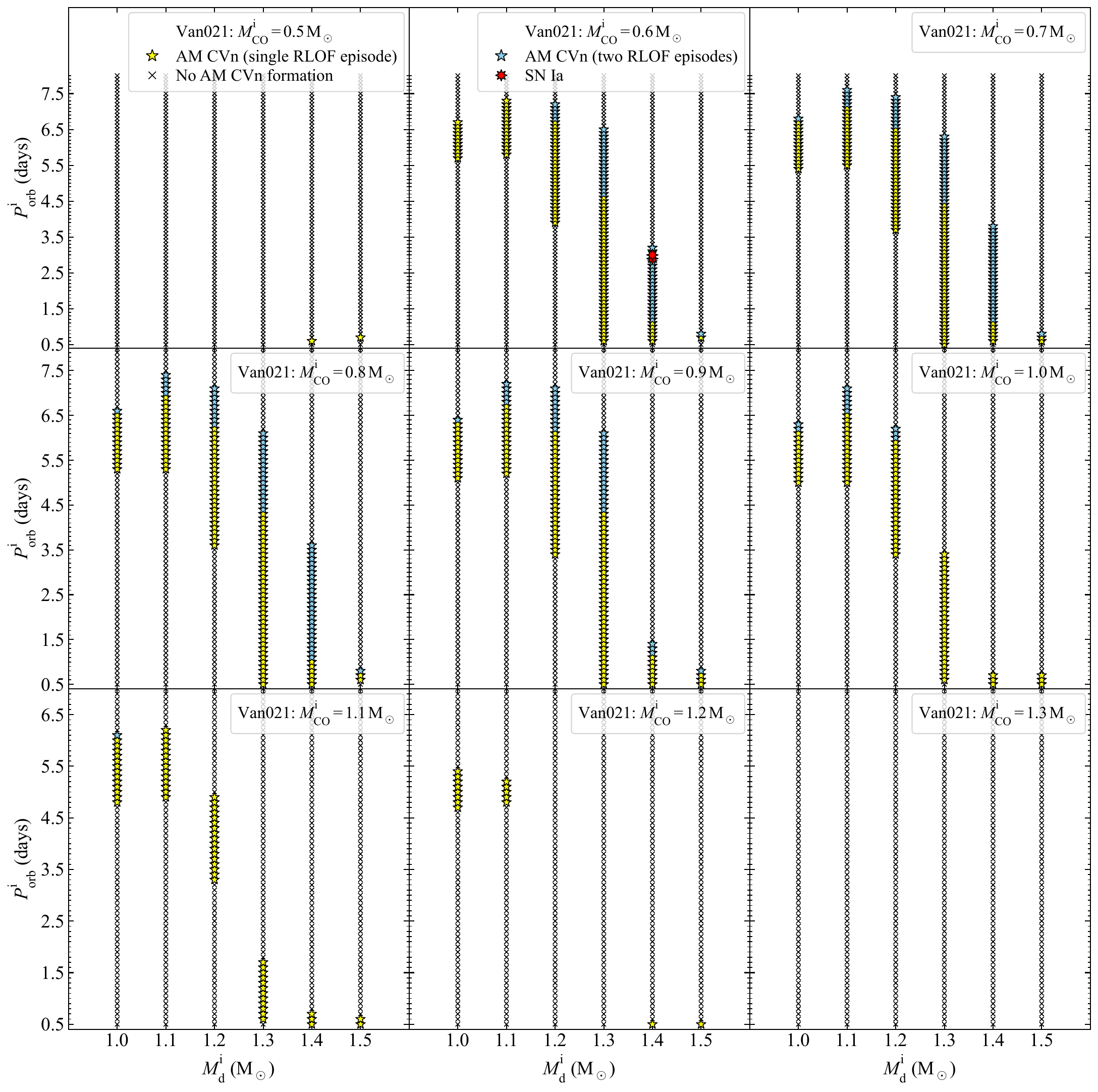}
    \caption{
    Initial parameter space for the formation of AM CVn systems under the Van021 MB prescription. Red symbols indicate systems in which the accretor can grow to the Chandrasekhar mass limit and explode as a Type Ia supernova. The other symbols have the same meaning as in Fig.~\ref{tho3:CARB_space}.
    }
    \label{tho3:Van021_space}
\end{figure*}

\clearpage

\end{appendix}

% %%%%%%%%%%%%%%%%%%%%%%%%%%%%%%%%%%%%%%%%%%%%%%%%%%%%%%%%%%%%%%
% Example below of non-structurated natbib references  
% To use the v8.3 macros with this form of composition of bibliography,
% the option "bibyear" should be added to the command line
% "\documentclass[bibyear]{aa}".
% %%%%%%%%%%%%%%%%%%%%%%%%%%%%%%%%%%%%%%%%%%%%%%%%%%%%%%%%%%%%%%

% \begin{thebibliography}{}

%   \bibitem[1966]{baker} Baker, N. 1966,
%       in Stellar Evolution,
%       ed.\ R. F. Stein,\& A. G. W. Cameron
%       (Plenum, New York) 333

%    \bibitem[1988]{balluch} Balluch, M. 1988,
%       A\&A, 200, 58

%    \bibitem[1980]{cox} Cox, J. P. 1980,
%       Theory of Stellar Pulsation
%       (Princeton University Press, Princeton) 165

%    \bibitem[1969]{cox69} Cox, A. N.,\& Stewart, J. N. 1969,
%       Academia Nauk, Scientific Information 15, 1

%    \bibitem[1980]{mizuno} Mizuno H. 1980,
%       Prog. Theor. Phys., 64, 544
   
%    \bibitem[1987]{tscharnuter} Tscharnuter W. M. 1987,
%       A\&A, 188, 55
  
%    \bibitem[1992]{terlevich} Terlevich, R. 1992, in ASP Conf. Ser. 31,
%       Relationships between Active Galactic Nuclei and Starburst Galaxies,
%       ed. A. V. Filippenko, 13

%    \bibitem[1980a]{yorke80a} Yorke, H. W. 1980a,
%       A\&A, 86, 286

%    \bibitem[1997]{zheng} Zheng, W., Davidsen, A. F., Tytler, D. \& Kriss, G. A.
%       1997, preprint
% \end{thebibliography}

\end{document}